%% file: main.tex
\documentclass{article}
\usepackage{graphicx}
\usepackage{booktabs}
\usepackage{amsmath,amssymb}
\usepackage{xcolor}
\usepackage{tikz}
\usetikzlibrary{arrows.meta,decorations.pathreplacing,patterns,calc}
\usepackage{pgfplots}\pgfplotsset{compat=1.18}
\input{figures/fig_styles}
\definecolor{qcorange}{HTML}{D9822B}\definecolor{qcbg}{HTML}{E4E4E4}
\definecolor{clgray}{HTML}{5B6770}\definecolor{clbg}{HTML}{EEF0F2}
\definecolor{eqblue}{HTML}{2B6CB0}\definecolor{eqbg}{HTML}{DCE9F7}
\definecolor{tabblue}{HTML}{1F77B4}\definecolor{taborange}{HTML}{FF7F0E}\definecolor{tabgreen}{HTML}{2CA02C}\definecolor{tabred}{HTML}{D62728}
\usepackage{hyperref}

\usepackage[accepted]{mlsys2025}
\makeatletter\renewcommand{\Notice@String}{Preprint.}\makeatother
\newif\ifshowrv\showrvfalse
\newcommand{\rv}[1]{\ifshowrv\textcolor{magenta}{#1}\else#1\fi}
\makeatletter\g@addto@macro\UrlBreaks{\do0\do1\do2\do3\do4\do5\do6\do7\do8\do9\do a\do b\do c\do d\do e\do f\do g\do h\do i\do j\do k\do l\do m\do n\do o\do p\do q\do r\do s\do t\do u\do v\do w\do x\do y\do z}\makeatother

\newcommand{\eqv}{\ensuremath{1.5\!\times\!10^{-7}}} %

\mlsystitlerunning{Amortized Quantum Layer Training for Language Models}

\begin{document}

\twocolumn[
\mlsystitle{Amortized Quantum Layer Training for Language Models}

\begin{mlsysauthorlist}
\mlsysauthor{Keun Jun Park}{amzn}
\mlsysauthor{Hangyeol Park}{amzn}
\end{mlsysauthorlist}
\mlsysaffiliation{amzn}{Amazon}
\mlsyscorrespondingauthor{Keun Jun Park}{keunjun@amazon.com}
\mlsyskeywords{Machine Learning, MLSys, Quantum Machine Learning, Simulation}

\vskip 0.3in

\begin{abstract}
The integration of quantum computing with large language models has been
gaining significant research interest. Recent studies have shown that
replacing linear projection layers in LLM components with parameterized
quantum circuits results in similar accuracy to classical LLMs while reducing
the number of parameters. Yet existing work focuses on accuracy, and there is
insufficient work on training cost, such as running circuits per
token, which limits scaling as models and token counts grow. This work
introduces \rv{a method that} builds each quantum layer's matrix once per training step and reuses it
for every token. Against TorchQuantum running the circuit once per token,
\rv{our method} speeds up the forward pass of a quantum layer by 25$\times$ at 4,096
tokens per step and 77$\times$ at 65,536 tokens. Building the matrix once contributes 1.2$\times$ and 13.3$\times$ of these speedups, and \rv{our engine} the rest. With the
baselines building the matrix once as well, \rv{our method} still makes the training step
6.2$\times$ faster than TorchQuantum and 12.9$\times$ faster than PennyLane, and each
added layer 38.9$\times$ and 84.7$\times$ cheaper, while maintaining output within a \eqv{} difference from baseline
methods.
At twelve qubits, \rv{our method} also needs over 4$\times$ less GPU memory than both
baselines.
\end{abstract}
]

\printAffiliationsAndNotice{}

\section{Introduction}
\input{figures/fig_layer}
Large language models (LLMs) have seen rapid development, resulting in a
variety of models such as Llama~\citep{llama}, GPT~\citep{gpt3},
Claude~\citep{claude3}, and more. The advancement of
LLMs has significantly influenced various aspects of everyday life, from help
with trivial decisions~\citep{chatgptuse} to researching complex scientific
problems~\citep{funsearch,alphaevolve}. However, improvement in model
performance often depends on the size of the model~\citep{kaplan,chinchilla}. To address this
challenge, several approaches have been explored, including
quantization~\citep{gptq}, pruning~\citep{sparsegpt}, and low-rank
decomposition~\citep{svdllm}. Another direction involves the integration of
quantum computing. Similar to LLMs, quantum computing has experienced rapid
progress and is transitioning from laboratory research to industrial
applications~\citep{ibmutility,googlewillow,quantinuumh2}, addressing real-world problems such as molecular chemistry with
IBM~\citep{ibmchem}, certified randomness for cryptography with JPMorgan and
Quantinuum~\citep{certrandom}, and magnetic-material simulation with
D-Wave~\citep{dwavesim}. Quantum LLMs, which integrate quantum technology into
LLMs, are a novel and broad area of research. Current quantum LLM literature
studies both the complete replacement of classical models with quantum
counterparts~\citep{quixer,qnlppractice} and the partial substitution of specific segments within LLMs. However,
limitations in scalability in current quantum hardware result in accuracy
challenges, which make full replacement difficult to compare against classical
LLMs~\citep{quixer,hyqut}. Recent studies by \citet{hyqut},
\citet{disentanglers}, and \citet{qasa} nonetheless show that replacing certain components
or layers of an LLM with quantum modules containing significantly fewer
parameters can achieve performance comparable to classical LLMs.
Training these layers is done in classical simulation rather than on quantum
hardware. These studies report accuracy and parameter
counts, not what it costs to train the layers they introduce. We measure a
single training step of a 10.65M-parameter nanoGPT~\citep{nanogpt} with six quantum layers at
229.8\,ms in PennyLane, even with the reuse of Section~\ref{sec:buildonce} applied. This cost grows with both the
number of substituted layers and the number of tokens in a step, so it limits
how large a model and how many layers can be studied.

Simulating a quantum
circuit, however, means applying many small matrices in sequence, and the cost of a
simulated training run comes largely from that structure rather than from the
arithmetic itself: on an A100, the forward pass of one nine-qubit layer in a straightforward PyTorch implementation takes 346$\times$ longer than its arithmetic and memory traffic would take at the GPU's peak
rate, and TorchQuantum is no faster (Section~\ref{sec:buildonce}). This well-known problem has been tackled in various ways.
\citet{vqcsim} compile a fixed circuit once and reuse the compiled form, and
they process many inputs together in a single pass; they find that most of the
time goes into starting each operation rather than running it. \citet{qandle}
address the same overhead from a different direction, precomputing the parts
of the circuit that do not change, combining several operations into a single
larger one so that fewer have to be started, and compiling the result.
However, every one of these simulators still runs the circuit once for each
input, and where they do process inputs together, they batch the inputs rather
than reuse the circuit itself. In the workloads they target, the input
values become part of the circuit itself, so every input needs its own circuit
and no work can be shared between them.

Unlike the workloads these simulators target, where the circuit changes as
the data changes, the circuit in a quantum LLM layer need not change with the
data. In amplitude-encoded designs, each token is loaded as the input
state of the circuit, while the gates
depend only on the trained parameters, so the circuit is identical for every
token in a training step. Since a quantum circuit is, by definition, a matrix
applied to its input state, the whole layer can be written as a single
matrix, and the output for any token is that token multiplied by this matrix.
In simulation, this matrix can be obtained by running the circuit only $d$
times on one-hot vectors, where $d$ is the hidden size of the model, since
each run returns one column of the matrix. Each token then needs only
one matrix multiplication instead of its own circuit run. A training step
would therefore need $d$ circuit runs rather than $T$, where $T = B \cdot s$ is
the number of tokens in the step for global batch size $B$ and sequence
length $s$. In LLM training, $T$ is usually much larger than $d$ because each
step processes many sequences at once, which leaves a large amount of repeated
work that current simulators do not remove.

Building on this observation, we present \rv{a training method} that leverages this
property of quantum LLM layers to make efficient use of the GPU. At each
training step, \rv{our method} builds the matrix of every quantum layer once from the
trained parameters and reuses it for all $T$ tokens, reducing the number of
circuit runs per step from $T$ to $d$. What remains is a dense matrix
multiplication per layer, which GPUs execute efficiently. We evaluate \rv{our method} on
a GPT-style model with quantum layers substituted into its blocks, against
TorchQuantum~\citep{torchquantum} and PennyLane~\citep{pennylane}, two
widely used quantum machine learning simulators. Against TorchQuantum running
the circuit once per token, \rv{our method} speeds up the forward pass of a quantum
layer by $25\times$ at $4{,}096$ tokens per step and by $77\times$ at
$65{,}536$ tokens. Building the matrix once contributes $1.2\times$ of this
speedup at $4{,}096$ tokens and $13.3\times$ at $65{,}536$ tokens, and \rv{our engine} contributes the rest. Even when both baselines also build the matrix once, \rv{our method} makes the training step 6.2$\times$ faster than TorchQuantum and 12.9$\times$
faster than PennyLane, and each additional quantum layer 38.9$\times$ and
84.7$\times$ cheaper, while
the outputs match theirs to within \eqv{}. Finally, at twelve qubits \rv{our method} needs over 4$\times$ less GPU memory than both baselines.

\section{Background and related work}

\subsection{Quantum LLM layers}\label{sec:bg-layers}
Quantum LLMs replace all or part of a large language model with
parameterized quantum circuits. Existing designs differ in which part of
attention they replace~\citep{qtsurvey}. In the most common design, circuits
compute the query, key, and value projections~\citep{qsann}. Other designs
compute pairwise attention scores~\citep{qmsan,qksan} or the entire attention
operation~\citep{qvit} on quantum states. We focus on the first design, in
which a circuit replaces a linear projection and the rest of the block
remains classical. The same structure applies to any linear projection in the
block; in our experiments it replaces the attention output projection.
Figure~\ref{fig:layer}a shows a transformer block in which this projection
has been replaced.

The state of $n$ qubits is a vector $\psi$ with $2^n$
entries~\citep{nielsenchuang}, and each added
qubit doubles that number (Figure~\ref{fig:layer}c). Its entries are called
amplitudes: measuring the state returns outcome $j$ with probability
$\lvert\psi_j\rvert^2$. These probabilities must sum to one,
$\sum_{j}\lvert\psi_j\rvert^2 = 1$, so every state vector has unit norm,
$\lVert\psi\rVert_2 = 1$. A circuit is a sequence of
gates, each of which multiplies this vector by a $2^n\times 2^n$ unitary
matrix. Gate matrices are complex in general, but when every entry is real,
as for $R_Y$ and CNOT, the matrix is orthogonal.
Each gate acts on only one or two qubits, so it is defined by a $2\times 2$
or $4\times 4$ matrix. A rotation gate on one qubit is a $2\times 2$ rotation
whose angle is a trainable parameter, and an entangling gate such as CNOT is
a $4\times 4$ permutation, so it only reorders entries. A state that
factorizes as $\psi=\psi_1\otimes\cdots\otimes\psi_n$, each $\psi_i$ the
state of one qubit, is called separable; any other state is entangled.
Rotations act one qubit at a time, so a circuit of rotations alone would give
a $U(\theta)$ of the form $R_Y(\theta_1)\otimes\cdots\otimes R_Y(\theta_n)$,
which sends $\psi_1\otimes\cdots\otimes\psi_n$ to
$R_Y(\theta_1)\psi_1\otimes\cdots\otimes R_Y(\theta_n)\psi_n$ and so can never
leave the separable states. The chain of CNOT gates is what couples the
qubits, and because each CNOT is a permutation matrix it adds that coupling
at almost no cost to simulate. The trainable weights
of the layer are therefore the rotation angles, $\theta_k$ in
Figure~\ref{fig:layer}b, and the whole circuit is the product of its gate
matrices, a single matrix $U(\theta)$. $U(\theta)$ thus plays the role of a
weight matrix, but one generated from a few angles rather than stored entry
by entry.

Designs in this family also differ in how a token enters the circuit.
QSANN~\citep{qsann} and QASA~\citep{qasa} turn each feature into the angle of
a rotation gate and read the output by measurement, and
HyQuT~\citep{hyqut} first compresses the token with a classical layer.
\citet{disentanglers} instead place a $d$-dimensional vector directly into
the state of $n=\lceil\log_2 d\rceil$ qubits, the smallest $n$ with
$2^n\ge d$, which is called amplitude encoding and is the encoding we use.
The token, zero-padded to $2^n$ entries, becomes the state vector, the circuit
multiplies it by $U(\theta)$, and the first $d$ entries of the result are the
layer's output. A state vector must have unit norm, but because $U(\theta)$
is linear the norm can be divided out before the circuit and multiplied back
afterwards, so in simulation the layer is the single matrix multiplication
$y = W(\theta)\,x$, where $W(\theta)$ is the top-left $d\times d$ block of
$U(\theta)$ (Figure~\ref{fig:layer}b). On hardware,
those entries cannot be read directly and could only be estimated from
repeated measurements.

This reduces the parameter count considerably. A circuit with $L$ layers has
one angle per qubit in each layer, $nL$ in total. For $d=384$, a classical
projection has $147{,}456$ weights, while a 9-qubit circuit with two layers
has 18. Published designs use 8 to 12 qubits and a circuit depth of at most
three, and replace only some of the
layers~\citep{hyqut,disentanglers,qasa,vqcarch}; our experiments use the
same setting.

\subsection{Training quantum layers in simulation}
Because quantum hardware is still limited in access, and running a training
workload on it remains slow and costly, most quantum machine learning
research, including the quantum LLM layers above, is carried out on classical
simulators of quantum circuits.
PennyLane~\citep{pennylane} made this practical for machine learning by
computing gradients of circuits through automatic differentiation and
connecting them to classical frameworks. As GPUs became the standard platform
for training, TorchQuantum~\citep{torchquantum} implemented state-vector
simulation directly in PyTorch~\citep{pytorch}, so that circuits run on the
GPU and a batch of inputs is processed in a single pass. These two are the
baselines in Section~\ref{sec:eval}, since both can run a quantum layer
inside an LLM and train it end to end.

Later work targets the remaining overhead. \citet{vqcsim} show that existing
frameworks spend most of their time dispatching and orchestrating many small
operations rather than doing arithmetic, and they compile a fixed circuit once
to remove this overhead. Qandle~\citep{qandle} caches gate matrices, splits large
circuits into smaller groups, and compiles the result with
\texttt{torch.compile}~\citep{pytorch2}. \citet{tqmlsim} find that the fastest way to simulate
a layer of gates depends on how many qubits it acts on, and
\citet{gpuaccel} combine gate fusion with backend selection and adaptive
precision on the GPU. \rv{Our engine} builds on several of these techniques, but \rv{our} main contribution is different: \rv{we build} the layer's matrix once per step and \rv{reuse} it for every token. The
closest form of reuse is in the tensor-network simulator of \citet{trev}, which
batches the parameter-shifted evaluations of one gradient because they share
a single circuit; that reuse stays within one gradient of an algorithm with no
input data, so it cannot run the layers studied here.

All of these simulators assume that each input needs its own circuit. In the
workloads they target, either there is no input data, as in variational
eigensolvers~\citep{vqe} and QAOA~\citep{qaoa}, or the input is encoded into
the gates, as in most quantum classifiers~\citep{havlicek,circuitcentric}, so every sample is a different circuit and batching the
inputs is the most that can be done. Applied to a quantum LLM layer, they
run the circuit once per token~\citep{qtsurvey}, so a training step with $T$
tokens runs it $T$ times in the forward pass and again in the backward pass
(Figure~\ref{fig:step}a). The quantum LLM layers of
Section~\ref{sec:bg-layers} do not fit this assumption, however: their gates
depend only on the trained parameters, so the circuit is the same for every
token. Running it once per token is therefore redundant, and \rv{our method} removes this redundancy.

\section{Methodology and implementation}

\subsection{Building the layer's matrix}\label{sec:build}

As Section~\ref{sec:bg-layers} showed, in simulation a quantum LLM layer
applies $W(\theta)$, the top-left $d\times d$ block of $U(\theta)$, to each
token. Column $j$ of $U(\theta)$ is $U(\theta)e_j$, the state the circuit
produces when its input is the basis vector $e_j$, which has a one in
position $j$ and zeros elsewhere. Column $j$ of $W(\theta)$ is therefore the
first $d$ entries of that state:
\begin{equation}
  W(\theta)_{:,j} = \bigl[\,U(\theta)\,e_j\,\bigr]_{0:d},
  \qquad 0 \le j < d.
  \label{eq:build}
\end{equation}
Running the circuit on $e_0, \dots, e_{d-1}$ yields $W(\theta)$
one column at a time. \rv{We run} all $d$ of them as a single batch, so
building the matrix is one batched simulation of $d$ states rather than $d$
separate runs. Basis vectors beyond index $d$ are never needed, because the
token is zero-padded above $d$ and those columns would only multiply zeros;
at $d=384$, this skips 128 of the 512 basis vectors.

The matrix is small. $W(\theta)$ has $d^2$ entries, the same as the classical
projection it replaces, and the batch of $d$ states holds $d\cdot 2^n < 2d^2$
values. Its size grows with the width of the layer, not exponentially with
anything that changes during training.

This works only when the token enters the circuit once, as its input state,
and the gates depend on $\theta$ alone. Some designs use data re-uploading~\citep{reupload},
placing the data into gate angles again later in the circuit. In that case
each token produces a different $U$, and there is no single $W(\theta)$ to
build. Two related works also differ from our setting. \citet{orthonn}
encode one feature per qubit and do not form the $d\times d$ matrix, and
\citet{beyondansatze} learn the unitary directly, so there is no gate
sequence to run.

\subsection{Build once, reuse for every token}
\label{sec:buildonce}
\input{figures/fig_step}
\input{figures/fig_buildonce}

\begin{algorithm}[tb]
  \caption{One optimizer step. $M$ is the number of gradient-accumulation
  micro-batches; $M=1$ is an ordinary step.}
  \label{alg:step}
\begin{algorithmic}[1]
  \STATE {\bfseries Input:} angles $\theta_l$ for each quantum layer $l$;
         the step's $T$ tokens as micro-batches $X_1,\dots,X_M$, one token
         per row; basis vectors $e_0,\dots,e_{d-1}$
  \STATE \emph{Build} (once per step, independent of $T$ and $M$):
  \FOR{each quantum layer $l$}
  \STATE $W_l \leftarrow$ the first $d$ entries of $U(\theta_l)\,e_j$,
         $j=0,\dots,d-1$, as one batched run; $G_l \leftarrow 0$
  \ENDFOR
  \STATE \emph{Apply} (all $T$ tokens; no circuit is simulated here):
  \FOR{$m=1$ {\bfseries to} $M$}
  \STATE $Y_l \leftarrow X_m W_l^{\top}$ at each quantum layer $l$
  \STATE backward; $G_l \leftarrow G_l + (\partial L/\partial Y_l)^{\top} X_m$
  \ENDFOR
  \STATE \emph{Carry back} (once per step):
  \FOR{each quantum layer $l$}
  \STATE $\mathrm{d}\theta_l \leftarrow$ backpropagate $G_l$ through the build
  \ENDFOR
  \STATE $\theta \leftarrow \texttt{optimizer\_update}(\theta,\mathrm{d}\theta)$
\end{algorithmic}
\end{algorithm}

Within one optimizer step, $\theta$ does not change, so $W(\theta)$ is the
same matrix for every token in that step, and \rv{we build} it once and \rv{reuse} it. Algorithm~\ref{alg:step} sets out the step. Each quantum layer builds its
matrix from the $d$ basis vectors, the tokens passed through the layer are
stacked into a matrix $X$ with one token per row, and the layer's output is
the matrix product $Y = X\,W(\theta)^{\top}$. The backward pass has the same
shape, since the gradient with respect to $W(\theta)$ is one more matrix
multiplication, $(\partial L/\partial Y)^{\top}X$, and reaches $\theta$
through that one build rather than through $T$ separate circuit runs
(Figure~\ref{fig:step}b).

\rv{Our method} therefore runs the circuit $d$ times per step instead of $T$ times, in
the forward pass and again in the backward pass. The bound on the saving is
$T/d$ rather than $T/2^n$, since \rv{our method} runs the circuit only on the first $d$
basis vectors (Section~\ref{sec:build}). The saving is a count of circuit
runs, so it does not depend on how a simulator represents a state or on which
gates a design uses. In our nanoGPT setting, a step holds
$T = 16\times 256 = 4{,}096$ tokens at $d = 384$, so the circuit runs 384
times instead of 4{,}096 times, a bound of $10.7\times$
(Figure~\ref{fig:step}c).

A bound on the work is not a measured speedup, so we measure the build-once
idea by itself. We time the forward pass of one layer at $d = 384$ with
TorchQuantum in two ways. The per-token method runs the circuit once for
every token, $T$ times in total, as the quantum LLM papers do. The build-once
method runs it once for each of the 384 basis vectors to form $W(\theta)$,
$d$ times in total. Since both methods use the same simulator, inputs and
process, the ratio of their times isolates the effect of building $W(\theta)$
once. The outputs agree to $3.9\times10^{-7}$ before anything is timed, and
each value is the median over three processes. Building once is
$1.0\times$ as fast at up to 1{,}024 tokens per step, $1.2\times$ at 4{,}096
tokens, $3.9\times$ at 16{,}384 tokens and $13.3\times$ at 65{,}536 tokens
(Figure~\ref{fig:buildonce}). On PennyLane the idea also grows with $T$, but later and more slowly, from
$1.0\times$ up to 4{,}096 tokens to $4.1\times$ at 65{,}536 tokens, because its
per-token call stays limited by launch overhead up to 4{,}096 tokens and
starts to grow only at 16{,}384 tokens.

The measured speedup remains well below the $T/d$ bound because TorchQuantum
does not run the tokens one at a time. It runs all $T$ token states through
the circuit in one batched call, and below about 4{,}000 tokens that call is
limited by launch overhead rather than by computation, so it costs the same
as the build: at 1{,}024 tokens, 6.49\,ms against 6.50\,ms. As $T$ grows from
512 to 65{,}536 tokens, the per-token call grows from 6.5\,ms to 99.9\,ms,
while the build grows only from 6.5\,ms to 7.5\,ms, since the build does not
depend on $T$ and only the product with the tokens does. At 65{,}536 tokens
the bound is $171\times$ and the measured speedup is $13.3\times$, because
the batched call becomes more efficient as its batch grows. The idea
therefore pays only when $T$ is well above $d$. Below that, the gain must
come from making each circuit run cheaper, which is what \rv{our engine} does
(Section~\ref{sec:impl}).

The factor is set by the batch rather than by the model, since $T$ is the
global batch size times the sequence length, a property of the training
configuration. A single 256-token sequence at $d = 384$ gives $T/d = 0.67$,
where \rv{our method} runs the circuit $1.5\times$ more often than a per-token
simulator. In LLM training a step usually holds far more tokens than a layer
is wide: GPT-3 6.7B, with $d = 4{,}096$, was trained on 2M tokens per
step~\citep{gpt3}, a bound of $512\times$.

With gradient accumulation, a step is split into micro-batches, each with its
own forward and backward pass, but $\theta$ changes only at the optimizer
update. One build therefore serves every micro-batch, and the $T$ in the bound
$T/d$ is the number of tokens in the whole step, not in one micro-batch. On
one GPU, for one uncompiled layer at GPT-2~\citep{gpt2} width, $d = 768$, splitting a step of 32{,}768 tokens into 16
micro-batches costs 155.11\,ms for forward, backward and optimizer when each micro-batch rebuilds the matrix and
22.30\,ms when they share one, a factor of $7.0\times$, and the gradients
agree to $5.04\!\times\!10^{-7}$. A simulator that runs the circuit once per
token cannot share a build, since it does not form the matrix.

Reusability is limited to one optimizer step, because $\theta$ changes at
every step and the build cannot be lifted out of the training loop. At
inference, $\theta$ is frozen, so $W(\theta)$ can be built once when the
model is loaded, and the layer becomes an ordinary linear layer. Training is
the case where the build stays inside the loop, and it is the case \rv{we address}.

\subsection{Implementation}\label{sec:impl}
\input{figures/tab_diagnosis}
\input{figures/fig_engine}

Building $W(\theta)$ once per step removes the $T$ circuit runs, but each
remaining run still costs far more than its compute.
Table~\ref{tab:diagnosis} profiles the forward pass of the nanoGPT layer,
nine qubits and two layers of rotations, on an A100, before any optimization. The computation and
memory traffic of the layer would take 0.0163\,ms at the GPU's peak rate, but
the measured time is 5.63\,ms, 346$\times$ longer. Building the eighteen
$2\times2$ rotation matrices takes 3.46\,ms, 62\% of the total, while applying
the CNOT ladder takes 0.03\,ms. Without automatic differentiation it is still
4.32\,ms. The GPU spends most of the time launching small operations rather
than computing, as \citet{vqcsim} observed for variational circuits. Each
rotation gate adds one such operation at every step, so the overhead grows
with the number of qubits, the depth of the circuit and the number of
quantum layers.

We reduce the number of operations in three steps
(Figure~\ref{fig:engine}a). First, as in Qandle~\citep{qandle} and
TQml~\citep{tqmlsim}, all rotation matrices of a layer are built from
$\theta$ in one batched operation instead of one at a time. This brings the
forward pass from 5.58\,ms (a separate run from Table~\ref{tab:diagnosis}) to 2.12\,ms and leaves the output unchanged.
Second, neighboring rotations are fused~\citep{gpuaccel}. Since rotations in
one layer affect different qubits, $k$ of them together form a single
$2^k\times 2^k$ matrix, and applying it is one operation instead of $k$.
With $k=5$ the forward pass falls to 1.22\,ms. Fusing all nine rotations of a
layer performs about 28$\times$ more computation than applying them one by
one, yet it is still faster at 1.01\,ms, which would not be possible if the
layer were compute-bound. However, the fused matrix grows as $4^k$, so the
best $k$ depends on the number of qubits, as \citet{tqmlsim} also found.
Third, the forward pass is compiled with \texttt{torch.compile}, which merges
the remaining operations and brings the time to 0.34\,ms. Together the three
steps make the forward pass 16.5$\times$ faster and the forward and backward
pass 11.9$\times$ faster. Fusion reorders floating-point operations and changes
results by about $3\times10^{-7}$; without it, the other two steps are 7.4$\times$
faster with identical output.

Two properties of the gates sit underneath those three steps rather than
adding to them. \rv{Our engine} simulates complex gates in complex arithmetic, but when
every gate is real, as RY and CNOT are, the state stays real and \rv{our engine} holds it in real fp32, and every time above is measured on such a state. Holding
the state in real fp32 halves its bytes, and it is also what makes the third
step possible, since the compiler does not generate code for complex
operations. In the build, the halved bytes save 1.1 to $1.4\times$, which Section~\ref{sec:general} measures. A CNOT
only reorders entries, so the CNOT ladder of a layer is applied as one fixed
permutation.

On several GPUs, tokens are split with standard data parallelism~\citep{pytorchddp}. For wide
layers, the build is also split, since each column of $W(\theta)$ is computed
independently, so each GPU runs the circuit on its share of the basis vectors
and the GPUs exchange the columns. Section~\ref{sec:multigpu} reports the
results.

\section{Experimental evaluation}\label{sec:eval}

\subsection{Setup}\label{sec:setup}

All single-GPU measurements run on one A100-SXM4-80GB with PyTorch~2.8 and CUDA~12.8. The two-GPU results of Section~\ref{sec:multigpu} come from two machines, since build sharding exchanges matrix columns and depends on the interconnect. Token data parallelism ran on two A100 80GB PCIe GPUs, and build sharding on two A100-SXM4-80GB GPUs connected by NVLink. TF32 is off for every headline number, since turning it on moves the outputs three orders of magnitude further from the baselines.

The model is a 10.65M-parameter nanoGPT with $d=384$ and six blocks, and we replace the attention output projection of each block with a quantum layer. A step holds 16 sequences of 256 tokens, so $T=4{,}096$. The shared-build experiment of Section~\ref{sec:buildonce} instead used one layer at GPT-2 width, where $d=768$, on one GPU.

We compare against TorchQuantum~\citep{torchquantum} and PennyLane~0.45.1~\citep{pennylane}. The end-to-end and layer-axis runs use PennyLane's \texttt{default.qubit} with backpropagation, which is the only device that differentiates \texttt{qml.state()}. We exclude \texttt{lightning.gpu}, which costs 35.3$\times$ more as $d$ grows from 1 to 384 while the other two do not change.

Only \rv{our method} is compiled with \texttt{torch.compile}, and both baselines run eagerly. Compiling TorchQuantum makes it slower, at 0.66$\times$ its eager speed, because TorchQuantum updates its state buffer in place and the compiler falls back. \rv{Our method} also holds its state in real fp32 while both baselines hold theirs in complex64, which neither offers a way to change; Sections~\ref{sec:general} and~\ref{sec:memory} measure what that is worth in time and in memory. Outputs are checked against each other before anything is timed, to about $10^{-7}$ in fp32, with fp64 as the reference.

\subsection{End-to-end training}\label{sec:e2e}
\input{figures/fig_endtoend}
\input{figures/fig_e2}
We first time one full training step of the nanoGPT model with six quantum layers (Figure~\ref{fig:endtoend}a). Fine-tuning, \rv{our method} takes 17.7\,ms per step against 110.1\,ms for TorchQuantum and 229.8\,ms for PennyLane, so the step is 6.2 and 12.9 times faster. Pre-training, where every parameter trains rather than the circuit alone, the three take 24.7, 112.0 and 232.3\,ms. All three ran in the same process, and the same run checks the outputs before it times them. \rv{Our method} matches TorchQuantum to $1.35\times10^{-7}$ and PennyLane to $1.49\times10^{-7}$.

These numbers are the gain from \rv{our engine} alone. TorchQuantum and PennyLane build $W(\theta)$ once here too, by the same method on their own simulators, so the comparison changes only the implementation and not the reuse of Section~\ref{sec:buildonce}. These speedups therefore understate \rv{the advantage of our method} over the per-token execution that the quantum LLM papers use. Against TorchQuantum running the circuit on every token, \rv{our} forward pass for one layer is $25\times$ faster at the same 4{,}096 tokens and $77\times$ faster at 65{,}536 tokens (Figure~\ref{fig:buildonce}). Building the matrix once contributes $1.2\times$ of this speedup at 4{,}096 tokens and $13.3\times$ at 65{,}536 tokens (Section~\ref{sec:buildonce}). \rv{Our method} keeps its state in real fp32, since RY and CNOT are real and the encoded activation is real, while both baselines hold theirs in \texttt{complex64}. Holding \rv{the state} in \texttt{complex64} costs \rv{our method} a factor of 1.8 and leaves it 3.6 times faster than TorchQuantum and 7.5 times faster than PennyLane (Table~\ref{tab:dtype}, a separate run with 4--6\% slower baselines), so most of the speedup does not depend on a real state.

What grows with the model is the cost of each substituted layer. Over five layer counts, the step time is linear in the number of quantum layers for all three systems, with slopes of 0.44\,ms per layer for \rv{our method}, 17.28\,ms for TorchQuantum, and 37.66\,ms for PennyLane, so each added layer costs $38.9\times$ less than in TorchQuantum and $84.7\times$ less than in PennyLane. Extrapolated to zero quantum layers, \rv{the step of our method} takes 14.50\,ms, which is the time spent in the rest of the model, whose work does not depend on the simulator. This is why one quantum layer shows a small gain and six show a large one.

To see whether the engine's gain holds beyond a small model, we ran the same fine-tuning step on two larger GPTs with random weights, at the same 4{,}096 tokens per step: one with the shape of GPT-2 XL (1.5B parameters, $d = 1{,}600$, 48 blocks) and one with the shape of GPT-3 6.7B ($d = 4{,}096$, 32 blocks). With all 48 blocks quantum, the 1.5B step takes 1.85\,s \rv{with our method} against 3.72\,s in TorchQuantum and 4.28\,s in PennyLane. The rest of the model takes the same 1.57\,s in all three, so the quantum layers add 18\% to this time \rv{with our method}, 137\% in TorchQuantum and 172\% in PennyLane. Each layer costs 5.8\,ms, compared with 44.8 and 56.4\,ms, or 7.8 and 9.8 times, respectively. At 6.7B, each baseline layer holds 3.0\,GB of GPU memory against 0.19\,GB for \rv{ours}, so on one 80\,GB A100 both baselines run out of memory from 16 quantum layers, while \rv{our method} trains a step with all 32 in 7.57\,s (Figure~\ref{fig:endtoend}b). Each layer costs 45.6\,ms, compared with 232.5 and 303.7\,ms, or 5.1 and 6.7 times, respectively. The ratio falls as the model grows because a wider layer is no longer bound by launch overhead in the baselines (Section~\ref{sec:general}), and because at 4{,}096 tokens per step a 1.5B layer sees 2.6 tokens per row of $W(\theta)$ and a 6.7B layer one, so there is little left to reuse the matrix over (Section~\ref{sec:buildonce}).

A single forward pass that agrees to \eqv{} does not show that training is unchanged, so we ran 1{,}000 fine-tuning steps with the data order fixed and compared the loss at every step, in Figure~\ref{fig:e2}. The largest per-step difference between \rv{our method} and PennyLane is $9.54\times10^{-7}$. Running \rv{our method} twice gives the same $9.54\times10^{-7}$, in every digit, so the two implementations differ by no more than two runs of the same code, and in fp64 the two agree to $8.9\times10^{-16}$. The final loss is 3.695204 for \rv{our method}, for a repeat of \rv{it}, and for PennyLane. A control that changes only the initial $\theta$ reaches 3.734299, and its per-step differences are up to $10^5$ times larger, so the test could have failed and did not. We fixed the criteria before the run.

\subsection{Generality}\label{sec:general}
\input{figures/fig_width}
\input{figures/tab_dtype}
\input{figures/tab_buildonce_dtype}
\input{figures/tab_build_dtype}

We check whether \rv{the advantage of our method} holds as the circuit design, the layer width and the state dtype change.

Building once applies to any design whose gates do not depend on the data, so it carries over to every design we test. Figure~\ref{fig:engine}b compares three designs at $d = 384$ and depth 2. \texttt{ry\_cx} and \texttt{brickwork\_so4} have real gates and are measured in real fp32; strongly entangling layers have complex gates and are measured in complex64. The engine speeds up the forward pass of \texttt{ry\_cx} by $21\times$, from 5.70\,ms to 0.27\,ms, and of \texttt{brickwork\_so4} by $3.0\times$, from 1.69\,ms to 0.57\,ms. For strongly entangling layers the engine adds only $1.07\times$ (2.62\,ms to 2.45\,ms), because the compiler does not generate code for complex operations, but these layers still keep the saving from building once instead of simulating every token.

We check whether this advantage holds as the layer widens from 9 to 12 qubits (Figure~\ref{fig:width}). At 12 qubits \rv{our method} is still $5.8\times$ faster than PennyLane, down from $21\times$ at 9 qubits. As $2^n$ grows, the build spends more of its time moving data than launching operations, and launch overhead is what the engine removes.

TorchQuantum and PennyLane simulate the state in complex64, while \rv{our method} can hold it in real fp32 when every gate is real. To show that \rv{the advantage of our method} does not come from this choice, we also run \rv{it} in complex64, where it cannot be compiled either, so it matches the baselines in both dtype and compilation. In the same dtype as the baselines, \rv{the training step of our method} is still $3.6\times$ faster than TorchQuantum and $7.5\times$ faster than PennyLane (Table~\ref{tab:dtype}). Both dtypes give the same result, with the imaginary part exactly zero and the real parts agreeing to $4.7\times10^{-10}$. In complex64, building once also pays off more. Measured on \rv{our} own engine rather than TorchQuantum's, building once is $1.7\times$ faster than simulating every token at 4{,}096 tokens and $13.9\times$ faster at 65{,}536 tokens, compared with $0.95\times$ and $5.1\times$ in real fp32 (Table~\ref{tab:buildonce_dtype}). Per-token simulation pays for complex arithmetic on every token, while the build pays for it only on the $d$ basis vectors.

When every gate is real, \rv{our method} can switch to real fp32, which the baselines cannot. In the training step, the real state alone is worth $1.05\times$, and the compilation it allows $1.71\times$, $1.8\times$ together (Table~\ref{tab:dtype}). Isolating the build at 9 to 12 qubits, the real state alone saves 1.1--$1.4\times$ over complex64, and together with compilation up to $3.7\times$ (Table~\ref{tab:build_dtype}).

Building once therefore applies to every design we test, and \rv{our method} stays faster than PennyLane at every width from 9 to 12 qubits, including in the baselines' dtype.

\subsection{Multi-GPU scaling}\label{sec:multigpu}
\input{figures/fig_multigpu}

Two mechanisms put a second GPU to work, and Figure~\ref{fig:multigpu} shows both. Each is measured as a whole step, forward, backward and optimizer. Splitting a step's tokens across GPUs is ordinary data parallelism (Figure~\ref{fig:multigpu}a). Each GPU repeats the build and handles half of the tokens, but the second GPU adds a fixed overhead, so a small step loses: at $16{,}384$ tokens, two GPUs take 7.21\,ms against 5.01\,ms on one, $0.69\times$. As the step grows, the halved token work outweighs this overhead, giving $1.53\times$ at $65{,}536$ tokens and 2.0--$2.1\times$ from $262{,}144$ tokens up to $2{,}097{,}152$ tokens.

The second mechanism splits the build itself (Figure~\ref{fig:multigpu}b), since each column of $W(\theta)$ is computed independently. Whether it pays is decided by the build rather than by the number of GPUs. Up to ten qubits the build is bound by kernel launches, so giving half the basis vectors to another GPU saves nothing, 1.00 of the full time at $d=384$. From eleven qubits it is bound by data, and at thirteen the division is close to ideal, 0.50 of the time on half the basis vectors and 0.26 on a quarter. On two GPUs connected by NVLink this is $1.02\times$, $1.06\times$ and $1.23\times$ at $d = 2{,}048$, $4{,}096$ and $8{,}192$, where the collectives move 116 to 197\,GB/s. On the two-GPU PCIe node the same sharding loses, $0.72$ to $0.83\times$, because its collectives move 1.2\,GB/s. The build divides the same way on both machines, so the interconnect, not the kernel, separates them. The sharded gradient matches the single-GPU gradient to $7.3\times10^{-14}$ in float64.

Both are therefore conditional, and we report the condition rather than the best case. Token parallelism needs a large step, and build sharding needs both a wide layer and a fast interconnect. When a step does not fit in GPU memory, splitting it into micro-batches that share one build (Section~\ref{sec:buildonce}) keeps the circuit cost of the step constant.

\subsection{Memory}\label{sec:memory}
\input{figures/fig_memory}
Building $W(\theta)$ means holding a $d\times d$ matrix through the step, so it is fair to ask what it costs. Figure~\ref{fig:memory} reports peak memory across one forward, backward and optimizer step. The matrix is a small part of \rv{the peak memory of our method}: at twelve qubits it takes 64\,MB of 448\,MB, or 14\%, and at nine qubits 1\,MB of 42\,MB, or 2.4\%. \rv{The peak of our method} is below both baselines at every width, $1.8\times$ lower at nine qubits and $7.7\times$ lower at twelve qubits, so the saving widens as the layer widens.

The dtype difference of Section~\ref{sec:setup} matters less for memory than for time. If \rv{our method} holds its state in \texttt{complex64} like the baselines, its peak at twelve qubits is still $4.1\times$ lower than PennyLane's, while its time advantage falls to $1.9\times$. Without compilation, switching to \texttt{complex64} doubles the state's bytes but raises \rv{the peak of our method} by only $1.05\times$ at nine qubits and $1.65\times$ at twelve qubits, because the model's activations stay real and dominate the peak.

As the number of tokens per step grows, every simulator's memory grows at the same rate, since the activations are $O(Td)$ for all of them, and \rv{the peak of our method} grows from 28\,MB to 1{,}288\,MB. What separates them is a fixed offset: at $d = 1{,}024$ the baselines hold 144\,MB more than \rv{ours}, the same at 4{,}096, 16{,}384 and 65{,}536 tokens.

TorchQuantum and PennyLane agree to the megabyte at almost every point, 74\,MB and 74\,MB, 232\,MB and 232\,MB, 1{,}432\,MB and 1{,}432\,MB. Two implementations landing on the same number places the cost in how both engines simulate the circuit, gate by gate, rather than in the details of one framework.

\section{Limitations and conclusion}

\rv{The saving of our method} is an amortization over the tokens of one optimizer step, capped at $T/d$, so it shrinks at both ends. A step with few tokens returns little: at $d=384$, a single sequence of 256 tokens gives $T/d=0.67$, so \rv{our method} runs the circuit more often than a per-token simulator. A wide layer, where $d$ approaches $T$, also returns little: our 6.7B-shaped run uses 4{,}096 tokens per step, matching the other experiments and fitting on one GPU, so $d$ and $T$ are both 4{,}096 and its per-layer gains come from the engine alone. Training at that scale typically uses far more tokens per step (Section~\ref{sec:buildonce}).

Building $W(\theta)$ requires that each token enter the circuit once as an input state, and the gates depend on $\theta$ alone. Designs that re-upload data into later gate angles give every token a different matrix, which we do not cover. The amplitude-encoded layer of \citet{disentanglers} qualifies; the angle-encoded QSANN and QASA do not.

Part of the measured gap comes from two settings that only \rv{our method} uses: it holds the state of a real gate set in real fp32, which neither baseline can do, and it is the only system compiled. Together they make \rv{the training step of our method} $1.8\times$ faster. Without either, \rv{our method} is still $3.6\times$ faster than TorchQuantum and $7.5\times$ faster than PennyLane (Table~\ref{tab:dtype}). With a complex gate set, \rv{our method} cannot be compiled and keeps only batched gate construction and fusion.

\rv{Our method} builds each quantum layer's matrix once per optimizer step and applies it to every token, with an engine that makes each remaining circuit run cheaper. Against TorchQuantum running the circuit for every token, the forward pass of one layer is $25\times$ faster at $4{,}096$ tokens per step and $77\times$ faster at $65{,}536$ tokens. Even when both baselines also build the matrix once per step, \rv{the training step of our method} is 6.2$\times$ and 12.9$\times$ faster than \rv{those of TorchQuantum and PennyLane}, with outputs that agree to \eqv{}. On a single GPU, \rv{our method} runs a training step of a model with the shape of GPT-3 6.7B and every block quantum, where both baselines run out of memory. LLMs have become an established research area, while quantum computing is only now moving from the laboratory into industry. Work that joins the two has so far focused on accuracy. We hope \rv{our method} lowers the cost of this work for the LLM community, so that which circuits learn well and how they behave at scale become questions answered by experiment rather than left open by the cost of simulation.

\bibliographystyle{mlsys2025}
\bibliography{refs}

\end{document}

%% file: figures/fig_styles.tex
\pgfplotsset{
  res/.style={
    width=7.4cm, height=5.0cm,
    tick label style={font=\scriptsize}, label style={font=\footnotesize},
    axis line style={line width=0.4pt}, tick style={line width=0.4pt},
    major tick length=2pt, xminorticks=false, yminorticks=false,
    ylabel style={yshift=-2pt}, xlabel style={yshift=2pt}, clip=false,
  },
  half/.style={res, width=4.0cm, height=4.0cm},
  inleg/.style={legend style={font=\scriptsize, draw=none, fill=white,
    fill opacity=0.85, text opacity=1, inner sep=1pt, row sep=-1.5pt,
    nodes={inner sep=1.2pt}}, legend cell align=left},
  inlegsmall/.style={inleg, legend style={font=\tiny, row sep=-2pt, column sep=2pt},},
  eq/.style={line width=0.9pt, tabblue, mark=*, mark size=1.3pt},
  eqp/.style={line width=0.9pt, tabblue, densely dashed, mark=square*, mark size=1.2pt, mark options={solid}},
  bl/.style={line width=0.9pt, taborange, mark=*, mark size=1.3pt},
  blp/.style={line width=0.9pt, taborange, densely dashed, mark=square*, mark size=1.2pt, mark options={solid}},
  bl2/.style={line width=0.9pt, tabgreen, mark=triangle*, mark size=1.6pt},
  bl2p/.style={line width=0.9pt, tabgreen, densely dashed, mark=*, mark size=1.3pt, mark options={solid}},
  tq/.style={line width=0.9pt, tabred, mark=triangle*, mark size=1.5pt},
  tqp/.style={line width=0.9pt, tabred, densely dashed, mark=square*, mark size=1.2pt, mark options={solid}},
}

%% file: figures/fig_layer.tex
\begin{figure*}[t]
\centering
\begin{tikzpicture}[
  font=\footnotesize, >={Stealth[length=4pt]},
  blk/.style={draw, line width=0.4pt, minimum height=0.55cm, minimum width=2.3cm},
  qbox/.style={draw, line width=0.5pt, fill=tabblue!18},
  gate/.style={draw, line width=0.4pt, fill=white, minimum width=0.7cm,
               minimum height=0.36cm, inner sep=0pt, font=\scriptsize},
  cell/.style={draw, line width=0.3pt, minimum size=0.22cm, inner sep=0pt},
  arr/.style={->, line width=0.4pt},
]

\node[blk] (qkv) at (1.2,0.9) {Q/K/V projections};
\node[blk] (att) at (1.2,1.85) {attention};
\node[blk, qbox] (prj) at (1.2,2.8) {output proj.\ $U(\theta)$};
\node[blk] (mlp) at (1.2,3.75) {MLP};
\foreach \a/\b in {qkv/att, att/prj, prj/mlp} \draw[arr] (\a) -- (\b);
\draw[arr] (1.2,0.25) -- (qkv);
\draw[arr] (mlp) -- (1.2,4.4);
\draw[line width=0.3pt, densely dotted] (-0.05,0.5) rectangle (2.45,4.15);
\node at (1.2,-0.55) {(a) Transformer block};

\draw[line width=0.3pt, densely dotted] (prj.north east) -- (3.05,4.35);
\draw[line width=0.3pt, densely dotted] (prj.south east) -- (3.05,0.55);

\foreach \k in {0,...,6} {
  \ifnum\k<5 \node[cell] at (3.45,3.95-0.26*\k) {}; \else \node[cell] at (3.45,3.95-0.26*\k) {\tiny 0}; \fi
}
\draw[decorate, decoration={brace, amplitude=3pt, mirror}, line width=0.3pt]
  (3.3,4.07) -- (3.3,2.9) node[midway, left=3pt] {$d$};
\draw[decorate, decoration={brace, amplitude=3pt}, line width=0.3pt]
  (3.6,4.07) -- (3.6,2.31) node[midway, right=1pt, font=\scriptsize] {$2^n$};
\node at (3.45,2.0) {$x/\lVert x\rVert$};

\begin{scope}[shift={(4.65,0)}]
  \draw[line width=0.4pt, densely dashed, fill=tabblue!6] (-0.12,1.55) rectangle (4.12,4.25);
  \foreach \y in {3.95, 3.4, 2.85, 1.85}
    \draw[line width=0.4pt] (0,\y) -- (4.0,\y);
  \node[font=\scriptsize] at (0.55,2.42) {$\vdots$};
  \node[font=\scriptsize] at (2.25,2.42) {$\vdots$};
  \foreach \x/\a/\b/\c/\d in {0.55/1/2/3/n, 2.25/n{+}1/n{+}2/n{+}3/2n} {
    \node[gate] at (\x,3.95) {$\theta_{\a}$};
    \node[gate] at (\x,3.4)  {$\theta_{\b}$};
    \node[gate] at (\x,2.85) {$\theta_{\c}$};
    \node[gate] at (\x,1.85) {$\theta_{\d}$};
    \foreach \j/\ya/\yb in {0/3.95/3.4, 1/3.4/2.85, 2/2.85/1.85} {
      \pgfmathsetmacro{\cx}{\x+0.55+0.27*\j}
      \draw[line width=0.4pt] (\cx,\ya) -- (\cx,\yb-0.09);
      \fill (\cx,\ya) circle (0.045);
      \draw[line width=0.4pt] (\cx,\yb) circle (0.09);
    }
  }
  \draw[decorate, decoration={brace, amplitude=3pt}, line width=0.3pt]
    (0.2,4.35) -- (1.65,4.35) node[midway, above=2pt, font=\scriptsize] {layer 1};
  \draw[decorate, decoration={brace, amplitude=3pt}, line width=0.3pt]
    (1.9,4.35) -- (3.35,4.35) node[midway, above=2pt, font=\scriptsize] {layer 2};
  \draw[decorate, decoration={brace, amplitude=3pt}, line width=0.3pt]
    (3.75,4.1) -- (3.75,1.7) node[midway, right=1pt, font=\scriptsize, fill=tabblue!6, inner sep=1pt] {$n$};
  \node[anchor=north, align=center] at (2.0,1.5)
    {$U(\theta)$: $n=\lceil \log_2 d\rceil$ qubits, $L$ layers};
\end{scope}
\draw[arr] (4.25,3.4) -- (4.5,3.4);
\draw[arr] (8.8,3.4) -- (9.02,3.4);

\foreach \k in {0,...,6} {
  \ifnum\k<5 \node[cell, fill=tabblue!30] at (9.22,3.95-0.26*\k) {}; \else \node[cell, pattern=north east lines] at (9.22,3.95-0.26*\k) {}; \fi
}
\draw[decorate, decoration={brace, amplitude=3pt}, line width=0.3pt]
  (9.37,4.07) -- (9.37,2.9) node[midway, right=2pt] {$d$};
\node at (9.22,2.0) {$y/\lVert x\rVert$};

\node at (6.65,0.6) {$y = W(\theta)\,x$};
\node[font=\scriptsize] at (6.65,0.2) {each box is a rotation $R_Y(\theta_k)$ with one angle; CNOTs have none};
\node at (6.4,-0.55) {(b) A quantum layer};

\begin{scope}[shift={(11.0,0)}]
  \def\u{0.0101562}   %
  \foreach \n/\m/\y in {1/2/4.05, 2/4/3.7, 3/8/3.35} {
    \node[anchor=east, font=\scriptsize] at (-0.1,\y) {$n{=}\n$};
    \foreach \k in {1,...,\m}
      \draw[line width=0.3pt] (0.24*\k-0.24,\y-0.1) rectangle +(0.2,0.2);
    \node[anchor=west, font=\scriptsize] at (0.24*\m+0.02,\y) {$2^{\n}$};
  }
  \node[font=\scriptsize] at (0.5,2.98) {$\vdots$};
  \foreach \n/\m/\y in {7/128/2.5, 8/256/2.05} {
    \node[anchor=east, font=\scriptsize] at (-0.1,\y) {$n{=}\n$};
    \draw[line width=0.35pt] (0,\y-0.12) rectangle (\m*\u,\y+0.12);
    \draw[line width=0.3pt] (\m*\u/2,\y-0.12) -- (\m*\u/2,\y+0.12);
  }
  \node[anchor=west, font=\scriptsize] at (128*\u+0.05,2.5) {$2^7=128$};
  \node[anchor=west, font=\scriptsize] at (256*\u+0.05,2.05) {$2^8=256$};
  \node[anchor=east, font=\scriptsize] at (-0.1,1.6) {$n{=}9$};
  \fill[tabblue!30] (0,1.48) rectangle (384*\u,1.72);
  \fill[pattern=north east lines] (384*\u,1.48) rectangle (512*\u,1.72);
  \draw[line width=0.35pt] (0,1.48) rectangle (512*\u,1.72);
  \draw[line width=0.3pt] (256*\u,1.48) -- (256*\u,1.72);
  \node[font=\scriptsize, fill=white, inner sep=1pt] at (448*\u,1.6) {zeros};
  \draw[line width=0.5pt, densely dashed, taborange] (384*\u,1.4) -- (384*\u,2.75);
  \node[anchor=south, font=\scriptsize] at (384*\u,2.75) {$d=384$};
  \node[anchor=north east, font=\scriptsize] at (512*\u,1.45) {$2^9=512$};
  \node at (2.4,-0.55) {(c) Why $n=\lceil\log_2 d\rceil$};
\end{scope}
\end{tikzpicture}
\caption{A quantum LLM layer. (a) The attention output projection of a
transformer block is replaced by a parameterized circuit $U(\theta)$. (b) The
token $x\in\mathbb{R}^d$, scaled to unit norm and zero-padded to $2^n$
entries, is the state of $n=\lceil\log_2 d\rceil$ qubits. Each of the $L$
layers applies one rotation per qubit and a chain of CNOT gates, and
$y=W(\theta)x$, where $W(\theta)$ is the top-left $d\times d$ block of
$U(\theta)$. (c) Each added qubit doubles the state; $d=384$ fits in nine
qubits.}
\label{fig:layer}
\end{figure*}
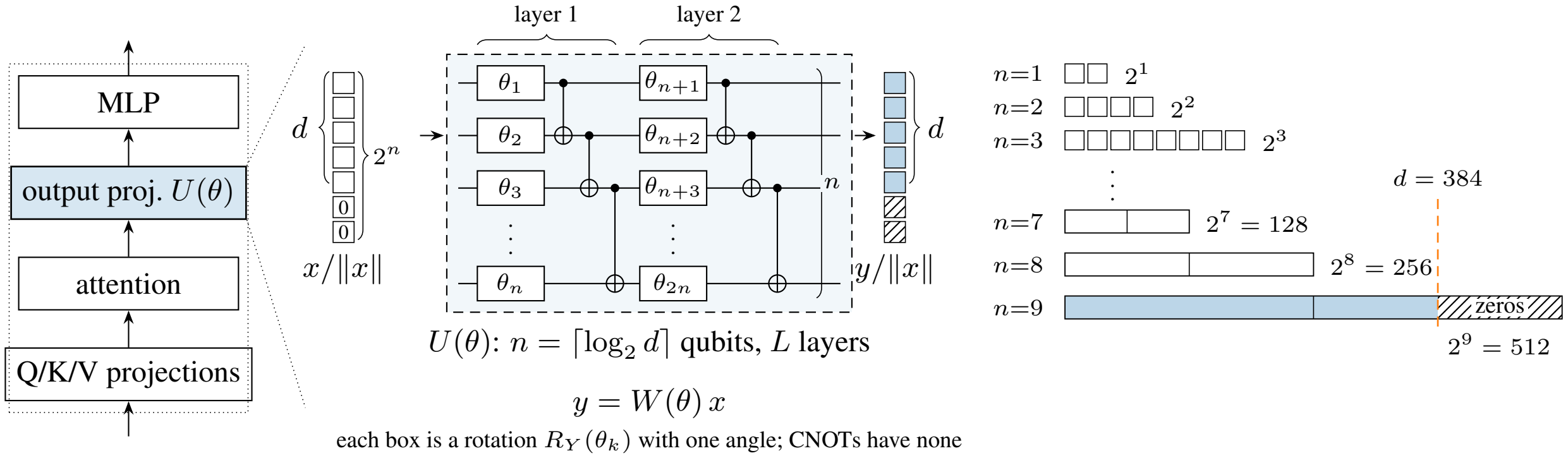

%% file: figures/fig_step.tex
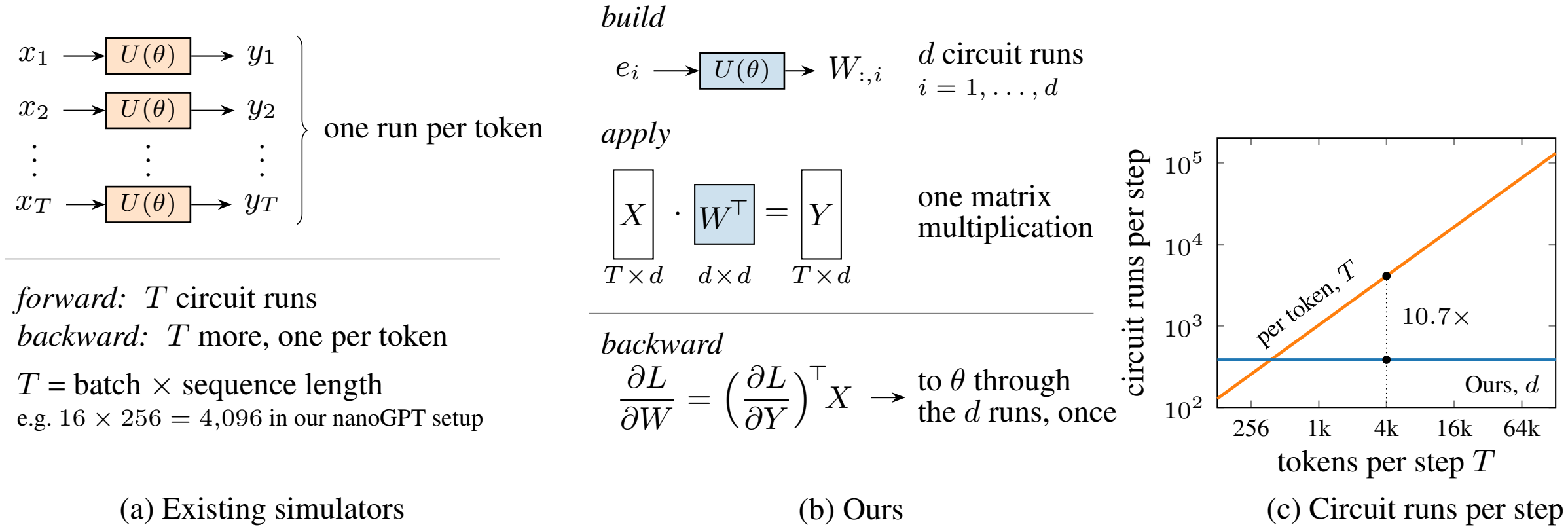
\begin{figure*}[t]
\centering
\begin{tikzpicture}[
  font=\footnotesize, >={Stealth[length=4pt]},
  ub/.style={draw, line width=0.5pt, fill=taborange!22, minimum width=0.85cm,
             minimum height=0.36cm, inner sep=1pt, font=\scriptsize},
  arr/.style={->, line width=0.4pt},
  barr/.style={->, line width=0.4pt, densely dashed},
]

\foreach \t/\y in {1/3.9, 2/3.35, T/2.4} {
  \node (xi) at (0.3,\y) {$x_{\t}$};
  \node[ub] (ui) at (1.45,\y) {$U(\theta)$};
  \node (yi) at (2.6,\y) {$y_{\t}$};
  \draw[arr] (xi) -- (ui); \draw[arr] (ui) -- (yi);
}
\node at (0.3,2.95) {$\vdots$}; \node at (1.45,2.95) {$\vdots$}; \node at (2.6,2.95) {$\vdots$};
\draw[decorate, decoration={brace, amplitude=3pt}, line width=0.3pt]
  (2.95,4.1) -- (2.95,2.2);
\node[anchor=west] at (3.1,3.15) {one run per token};
\draw[line width=0.3pt, gray] (0,1.85) -- (5.0,1.85);
\node[anchor=north west, align=left] at (0,1.7)
  {\textit{forward:} \ $T$ circuit runs\\[1pt]
   \textit{backward:} \ $T$ more, one per token\\[4pt]
   $T$ = batch $\times$ sequence length\\[-1pt]
   {\scriptsize e.g.\ $16\times256 = 4{,}096$ in our nanoGPT setup}};
\node at (2.6,-0.7) {(a) Existing simulators};

\begin{scope}[shift={(6.0,0)}, ub/.append style={fill=tabblue!22}]
  \node[anchor=west] at (-0.1,4.3) {\textit{build}};
  \node (ei) at (0.3,3.75) {$e_i$};
  \node[ub] (ue) at (1.45,3.75) {$U(\theta)$};
  \node (wi) at (2.6,3.75) {$W_{:,i}$};
  \draw[arr] (ei) -- (ue); \draw[arr] (ue) -- (wi);
  \node[anchor=west, align=left] at (3.1,3.75) {$d$ circuit runs\\[-1pt]
    {\scriptsize $i=1,\ldots,d$}};

  \node[anchor=west] at (-0.1,3.1) {\textit{apply}};
  \draw[line width=0.4pt] (0.15,1.85) rectangle (0.55,2.75);
  \node at (0.35,2.3) {$X$};
  \node[font=\scriptsize] at (0.35,1.68) {$T\!\times\! d$};
  \node at (0.8,2.3) {$\cdot$};
  \draw[line width=0.4pt, fill=tabblue!22] (0.97,2.0) rectangle (1.57,2.6);
  \node at (1.27,2.3) {$W^{\!\top}$};
  \node[font=\scriptsize] at (1.27,1.68) {$d\!\times\! d$};
  \node at (1.8,2.3) {$=$};
  \draw[line width=0.4pt] (2.05,1.85) rectangle (2.45,2.75);
  \node at (2.25,2.3) {$Y$};
  \node[font=\scriptsize] at (2.25,1.68) {$T\!\times\! d$};
  \node[anchor=west, align=left] at (3.1,2.3) {one matrix\\[-1pt]multiplication};

  \draw[line width=0.3pt, gray] (-0.1,1.3) -- (5.0,1.3);
  \node[anchor=west] at (-0.1,1.0) {\textit{backward}};
  \node[anchor=west] at (0.05,0.45)
    {$\dfrac{\partial L}{\partial W}=\Bigl(\dfrac{\partial L}{\partial Y}\Bigr)^{\!\top}\! X$};
  \draw[arr] (2.75,0.45) -- (3.1,0.45);
  \node[anchor=west, align=left] at (3.1,0.45)
    {to $\theta$ through\\[-1pt]the $d$ runs, once};
  \node at (2.55,-0.7) {(b) \rv{Ours}};
\end{scope}

\begin{scope}[shift={(12.25,0.35)}]
\begin{axis}[
  width=5.0cm, height=4.3cm, xminorticks=false, yminorticks=false, xmode=log, ymode=log, log basis x=2,
  xmin=128, xmax=131072, ymin=100, ymax=200000,
  xtick={256,1024,4096,16384,65536},
  xticklabels={256,1k,4k,16k,64k},
  ytick={100,1000,10000,100000},
  yticklabels={$10^2$,$10^3$,$10^4$,$10^5$},
  tick label style={font=\scriptsize}, label style={font=\footnotesize},
  xlabel={tokens per step $T$}, ylabel={circuit runs per step},
  ylabel style={yshift=-3pt}, xlabel style={yshift=3pt},
  axis line style={line width=0.4pt}, tick style={line width=0.4pt},
  major tick length=2pt, clip=false,
]
  \addplot[line width=0.9pt, taborange, domain=128:131072, samples=2] {x};
  \addplot[line width=0.9pt, tabblue, domain=128:131072, samples=2] {384};
  \draw[line width=0.3pt, densely dotted] (axis cs:4096,100) -- (axis cs:4096,4096);
  \fill (axis cs:4096,4096) circle (1.2pt);
  \fill (axis cs:4096,384) circle (1.2pt);
  \node[font=\scriptsize, anchor=west] at (axis cs:4300,1250) {$10.7\times$};
  \node[font=\scriptsize, rotate=37, anchor=south] at (axis cs:1100,1100) {per token, $T$};
  \node[font=\scriptsize, anchor=north east] at (axis cs:120000,350) {\rv{Ours}, $d$};
\end{axis}
\node at (2.0,-1.05) {(c) Circuit runs per step};
\end{scope}
\end{tikzpicture}
\caption{One training step through a quantum layer. (a) Existing simulators
run the circuit once per token, $T$ times in the forward pass and again in
the backward pass. (b) \rv{Our method} runs it once on each basis vector $e_i$ to build
$W(\theta)$, computes $Y = XW(\theta)^{\top}$, and reaches $\theta$ in the
backward pass through the same $d$ runs. (c) Circuit runs per pass fall from
$T$ to $d$, a bound of $10.7\times$ in our nanoGPT setup ($T = 4{,}096$,
$d = 384$).}
\label{fig:step}
\end{figure*}

%% file: figures/fig_buildonce.tex
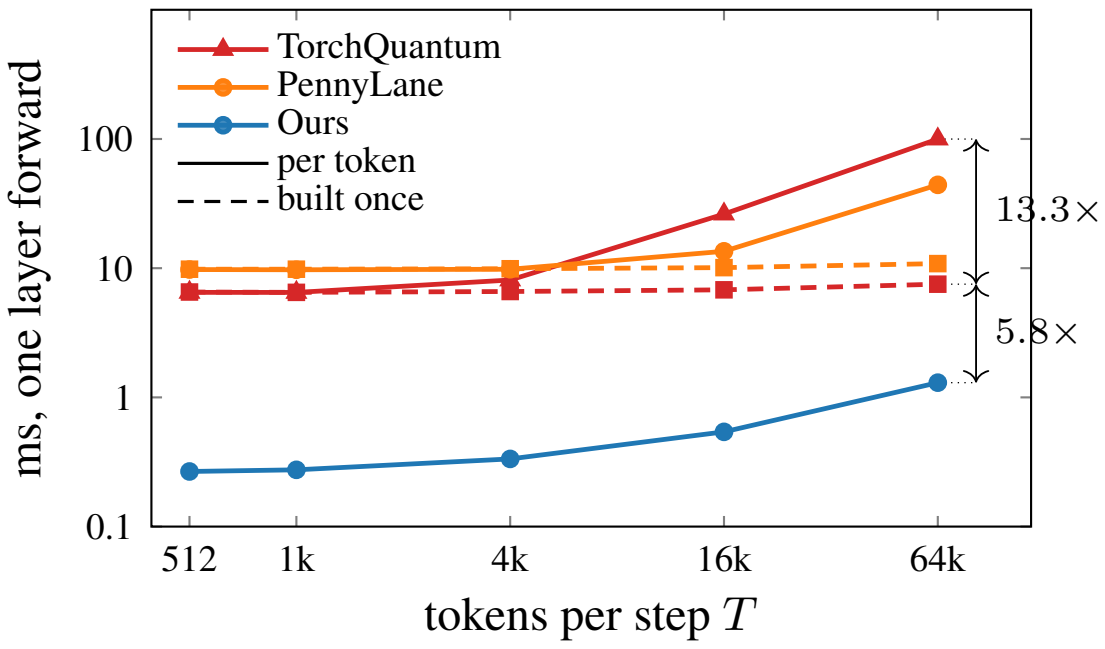
\begin{figure}[t]
\centering
\begin{tikzpicture}[font=\footnotesize]
\begin{axis}[res,
  xmode=log, ymode=log, log basis x=2, xmin=400, xmax=120000, ymin=0.1, ymax=1000,
  xtick={512,1024,4096,16384,65536}, xticklabels={512,1k,4k,16k,64k},
  ytick={0.1,1,10,100}, yticklabels={0.1,1,10,100},
  xlabel={tokens per step $T$}, ylabel={ms, one layer forward},
  inleg, legend style={at={(0.02,0.98)}, anchor=north west}]
  \addplot[tq]  coordinates {(512,6.50)(1024,6.49)(4096,8.10)(16384,26.23)(65536,99.85)};
  \addlegendentry{TorchQuantum}
  \addplot[tqp, forget plot] coordinates {(512,6.54)(1024,6.50)(4096,6.60)(16384,6.80)(65536,7.52)};
  \addplot[bl]
    coordinates {(512,9.76)(1024,9.72)(4096,9.81)(16384,13.51)(65536,44.16)};
  \addlegendentry{PennyLane}
  \addplot[blp, forget plot]
    coordinates {(512,9.82)(1024,9.82)(4096,9.90)(16384,10.10)(65536,10.85)};
  \addplot[eq]  coordinates {(512,0.267)(1024,0.275)(4096,0.334)(16384,0.541)(65536,1.300)};
  \addlegendentry{\rv{Ours}}
  \addlegendimage{black, line width=0.6pt}\addlegendentry{per token}
  \addlegendimage{black, line width=0.6pt, densely dashed}\addlegendentry{built once}
  \draw[<->, line width=0.35pt] (axis cs:84000,99.85) -- (axis cs:84000,7.52)
    node[midway, right, font=\scriptsize] {$13.3\times$};
  \draw[<->, line width=0.35pt] (axis cs:84000,7.52) -- (axis cs:84000,1.30)
    node[midway, right, font=\scriptsize] {$5.8\times$};
  \draw[line width=0.25pt, densely dotted] (axis cs:65536,99.85) -- (axis cs:84000,99.85);
  \draw[line width=0.25pt, densely dotted] (axis cs:65536,7.52) -- (axis cs:84000,7.52);
  \draw[line width=0.25pt, densely dotted] (axis cs:65536,1.30) -- (axis cs:84000,1.30);
\end{axis}
\end{tikzpicture}
\caption{Forward pass of one layer as the step grows, $d=384$. \rv{Ours} builds $W(\theta)$ once with \rv{our} engine. The gap between a simulator's
per-token and built-once lines is the build-once idea, and the gap from
built-once TorchQuantum to \rv{ours} is the engine. \rv{Ours} is $25\times$ faster
than per-token TorchQuantum at $4{,}096$ tokens and $77\times$ at
$65{,}536$ tokens. PennyLane, from a separate run, shows the idea later,
$1.0\times$ up to $4{,}096$ tokens and $4.1\times$ at $65{,}536$ tokens.}
\label{fig:buildonce}
\end{figure}

%% file: figures/tab_diagnosis.tex
\begin{table}[t]\centering\small
\caption{The workload is op-dispatch-bound. A100-SXM4-80GB, $n{=}9$ ($d{=}384$, the nanoGPT layer),
depth 2, $50\times5$ repeats, spread ${<}1\%$.}
\label{tab:diagnosis}
\begin{tabular}{lr}
\toprule
roofline for these FLOPs and bytes & 0.0163\,ms \\
measured forward & 5.63\,ms \\
\textbf{ratio} & \textbf{346$\times$} \\
\midrule
building eighteen $2{\times}2$ gate matrices & 3.46\,ms (62\%) \\
the fused CX ladder & 0.03\,ms (0.5\%) \\
forward under \texttt{no\_grad} & 4.32\,ms \\
\bottomrule
\end{tabular}
\end{table}

%% file: figures/fig_engine.tex
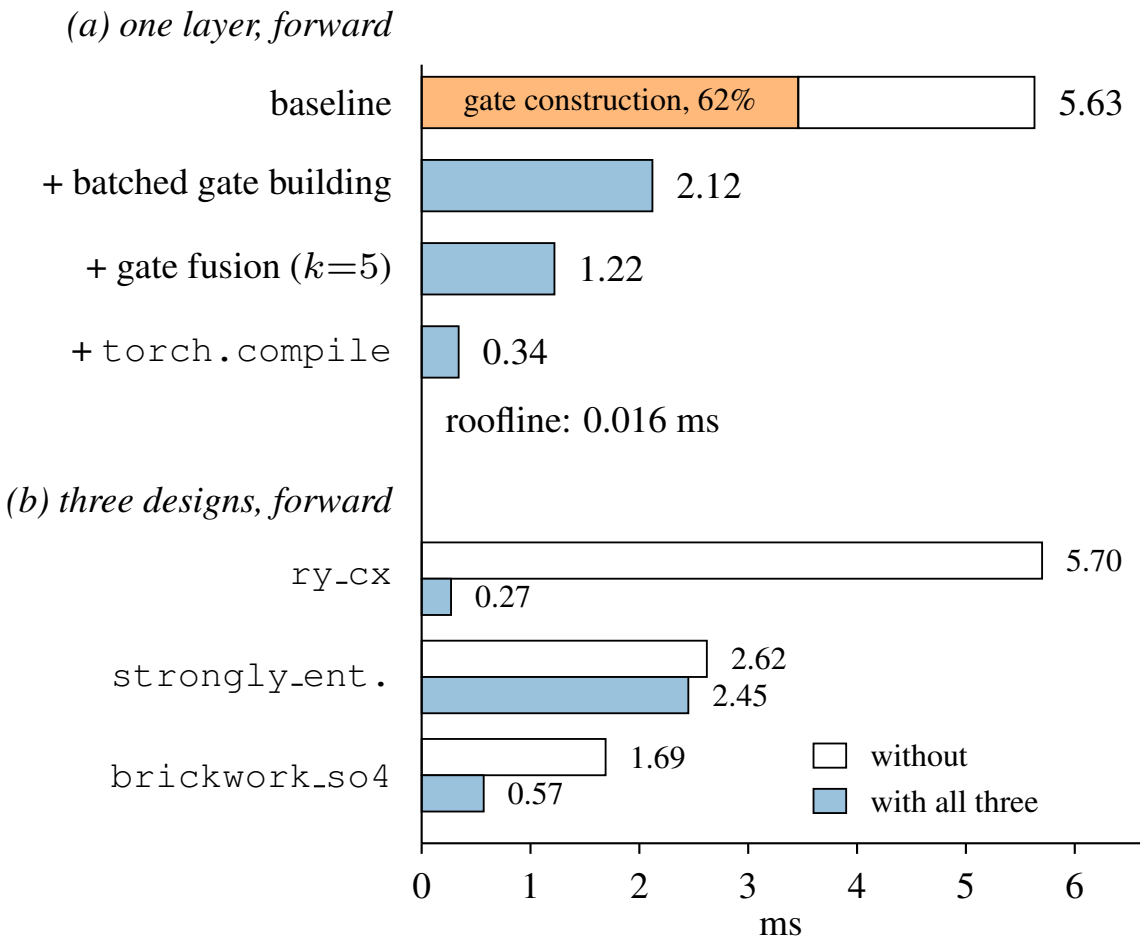
\begin{figure}[t]
\centering
\begin{tikzpicture}[font=\footnotesize, x=0.72cm, y=1cm]
  \def\h{0.17}
  \foreach \lab/\v/\y in {{+ batched gate building}/2.12/2.3,
                          {+ gate fusion ($k{=}5$)}/1.22/1.75,
                          {+ \texttt{torch.compile}}/0.34/1.2} {
    \fill[tabblue!45] (0,\y-\h) rectangle (\v,\y+\h);
    \draw[line width=0.35pt] (0,\y-\h) rectangle (\v,\y+\h);
    \node[anchor=east, font=\scriptsize] at (-0.1,\y) {\lab};
    \node[anchor=west, font=\scriptsize] at (\v+0.05,\y) {\v};
  }
  \fill[taborange!55] (0,2.85-\h) rectangle (3.46,2.85+\h);
  \draw[line width=0.35pt] (0,2.85-\h) rectangle (3.46,2.85+\h);
  \draw[line width=0.35pt] (3.46,2.85-\h) rectangle (5.63,2.85+\h);
  \node[font=\tiny] at (1.73,2.85) {gate construction, 62\%};
  \node[anchor=east, font=\scriptsize] at (-0.1,2.85) {baseline};
  \node[anchor=west, font=\scriptsize] at (5.68,2.85) {5.63};
  \node[anchor=west, font=\scriptsize] at (0.05,0.75) {roofline: 0.016 ms};
  \node[anchor=east, font=\scriptsize] at (-0.1,3.35) {\itshape (a) one layer, forward};

  \node[anchor=east, font=\scriptsize] at (-0.1,0.2) {\itshape (b) three designs, forward};
  \foreach \lab/\a/\b/\y in {\texttt{ry\_cx}/5.70/0.27/-0.3,
                             \texttt{strongly\_ent.}/2.62/2.45/-0.95,
                             \texttt{brickwork\_so4}/1.69/0.57/-1.6} {
    \draw[line width=0.35pt] (0,\y) rectangle (\a,\y+0.24);
    \fill[tabblue!45] (0,\y-0.24) rectangle (\b,\y);
    \draw[line width=0.35pt] (0,\y-0.24) rectangle (\b,\y);
    \node[anchor=east, font=\scriptsize] at (-0.1,\y) {\lab};
    \node[anchor=west, font=\tiny] at (\a+0.05,\y+0.12) {\a};
    \node[anchor=west, font=\tiny] at (\b+0.05,\y-0.12) {\b};
  }
  \draw[line width=0.35pt] (3.6,-1.55) rectangle +(0.3,0.16);
  \node[anchor=west, font=\tiny] at (3.95,-1.47) {without};
  \fill[tabblue!45] (3.6,-1.85) rectangle +(0.3,0.16);
  \draw[line width=0.35pt] (3.6,-1.85) rectangle +(0.3,0.16);
  \node[anchor=west, font=\tiny] at (3.95,-1.77) {with all three};

  \draw[line width=0.4pt] (0,-2.05) -- (6.6,-2.05);
  \draw[line width=0.4pt] (0,-2.05) -- (0,3.1);
  \foreach \t in {0,1,...,6} {
    \draw[line width=0.4pt] (\t,-2.05) -- (\t,-2.12);
    \node[font=\scriptsize, anchor=north] at (\t,-2.12) {\t};
  }
  \node[font=\scriptsize] at (3.3,-2.6) {ms};
\end{tikzpicture}
\caption{The simulation engine on an A100, $d=384$ on nine qubits, depth 2.
(a) Forward time of one layer as each change is added; outputs agree to
$3\times10^{-7}$ or better, and gate construction is 62\% of the baseline.
(b) Forward time of three designs without and with all three changes; the
complex gates of \texttt{strongly\_entangling} gain little, because the
compiler does not generate code for complex operations.}
\label{fig:engine}
\end{figure}

%% file: figures/fig_endtoend.tex
\begin{figure}[t]
\centering
\begin{tikzpicture}[font=\footnotesize]
\begin{axis}[res, name=ea, height=4.0cm,
  xmin=0.5, xmax=6.5, ymin=0, ymax=250, xtick={1,2,3,4,5,6},
  ytick={0,50,100,150,200,250},
  xlabel={quantum layers}, ylabel={ms per training step},
  inleg, legend style={at={(0.02,0.98)}, anchor=north west}]
  \addplot[bl]  coordinates {(1,44.0)(2,79.6)(3,121.3)(4,156.1)(6,231.8)};
  \addlegendentry{PennyLane}
  \addplot[blp, forget plot] coordinates {(1,46.6)(2,82.0)(3,123.9)(4,160.1)(6,235.7)};
  \addplot[tq]  coordinates {(1,24.8)(2,40.1)(3,58.6)(4,75.5)(6,110.6)};
  \addlegendentry{TorchQuantum}
  \addplot[tqp, forget plot] coordinates {(1,31.8)(2,42.4)(3,61.0)(4,78.4)(6,112.7)};
  \addplot[eq]  coordinates {(1,15.1)(2,15.2)(3,15.6)(4,16.6)(6,17.1)};
  \addlegendentry{\rv{Ours}}
  \addplot[eqp, forget plot] coordinates {(1,22.7)(2,23.3)(3,23.7)(4,24.1)(6,24.3)};
  \addlegendimage{black, line width=0.6pt}\addlegendentry{fine-tune}
  \addlegendimage{black, line width=0.6pt, densely dashed}\addlegendentry{pre-train}
  \node[font=\scriptsize, anchor=north west] at (axis cs:4.6,182) {37.7 ms/layer};
  \node[font=\scriptsize, anchor=north east] at (axis cs:6.45,100) {17.3 ms/layer};
  \node[font=\scriptsize, anchor=south east] at (axis cs:6.45,27) {0.44 ms/layer};
\end{axis}
\node[font=\footnotesize] at ($(ea.south)+(0,-1.05)$) {(a) nanoGPT, 10.65M};

\begin{axis}[res, name=eb, height=4.0cm, at={(0,-4.25cm)},
  xmode=log, log basis x=2, xmin=0.8, xmax=40,
  xtick={1,4,8,16,32}, xticklabels={1,4,8,16,32},
  ymin=6, ymax=9, ytick={6,7,8,9},
  xlabel={quantum layers (of 32 blocks)}, ylabel={s per training step}]
  \addplot[bl] coordinates {(1,6.4136)(4,7.3247)(8,8.5397)};
  \addplot[tq] coordinates {(1,6.3435)(4,7.0414)(8,7.9707)};
  \addplot[eq] coordinates {(1,6.1578)(4,6.2928)(8,6.4761)(16,6.8413)(32,7.5714)};
  \node[font=\scriptsize]    at (axis cs:16,8.75) {$\times$};
  \node[font=\scriptsize]    at (axis cs:32,8.75) {$\times$};
  \node[font=\scriptsize, anchor=north, align=center] at (axis cs:22.6,8.6)
    {out of memory\\[-1pt](both baselines)};
  \node[font=\scriptsize, anchor=north west, align=left]
    at (axis cs:9.5,6.5) {45.6 ms/layer};
\end{axis}
\node[font=\footnotesize] at ($(eb.south)+(0,-1.05)$) {(b) 6.7B-parameter GPT, fine-tuning};
\end{tikzpicture}
\caption{Training step time as quantum layers replace more attention output
projections, at $4{,}096$ tokens per step. All three systems build
$W(\theta)$ once, so the gap is the engine; the slope is the cost of one
more layer. (a)~nanoGPT ($d=384$). (b)~A GPT with the shape of GPT-3
6.7B~\citep{gpt3} ($d=4{,}096$), random weights, frozen base: both baselines
run out of memory from 16 layers.}
\label{fig:endtoend}
\end{figure}
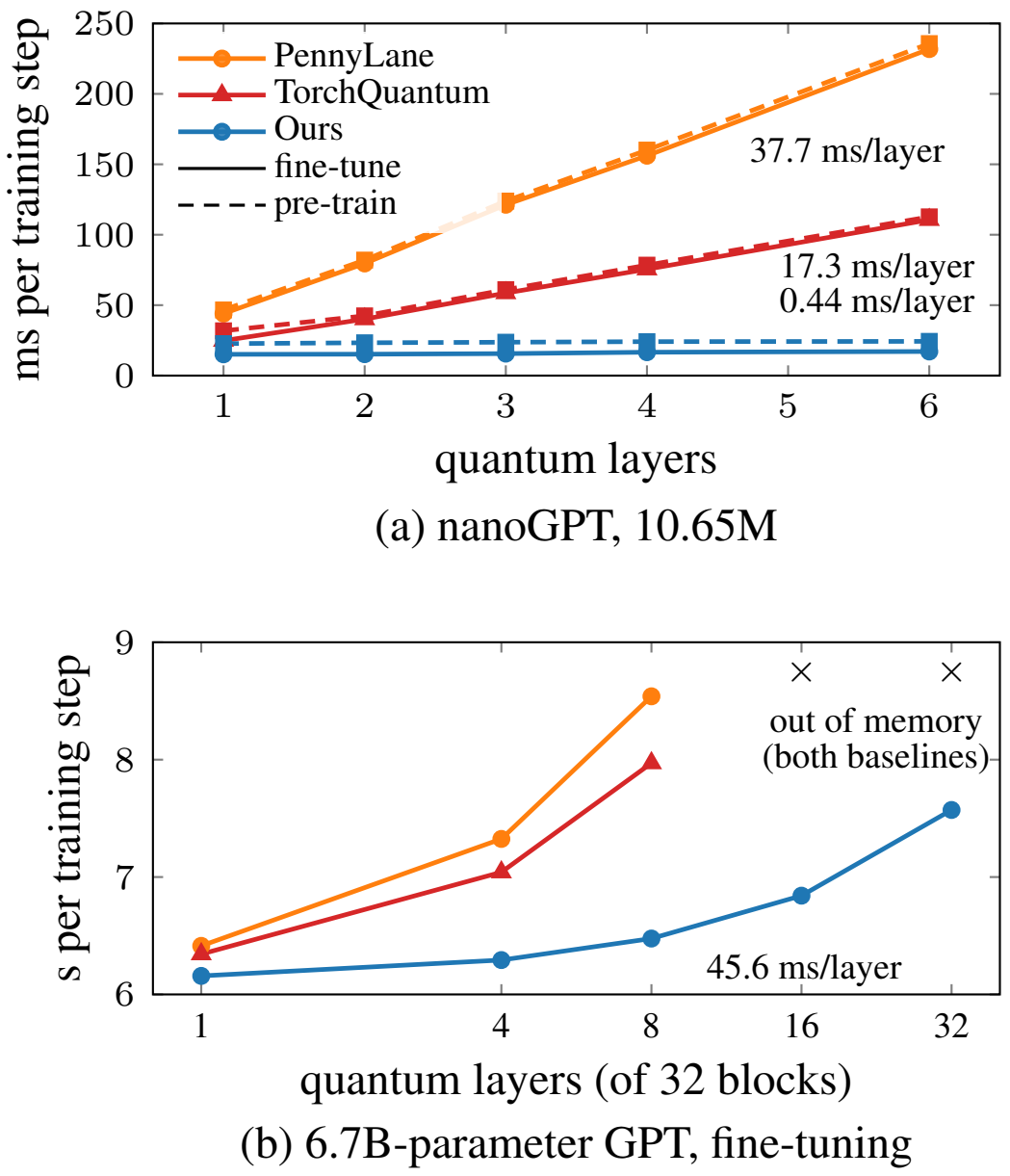

%% file: figures/fig_e2.tex
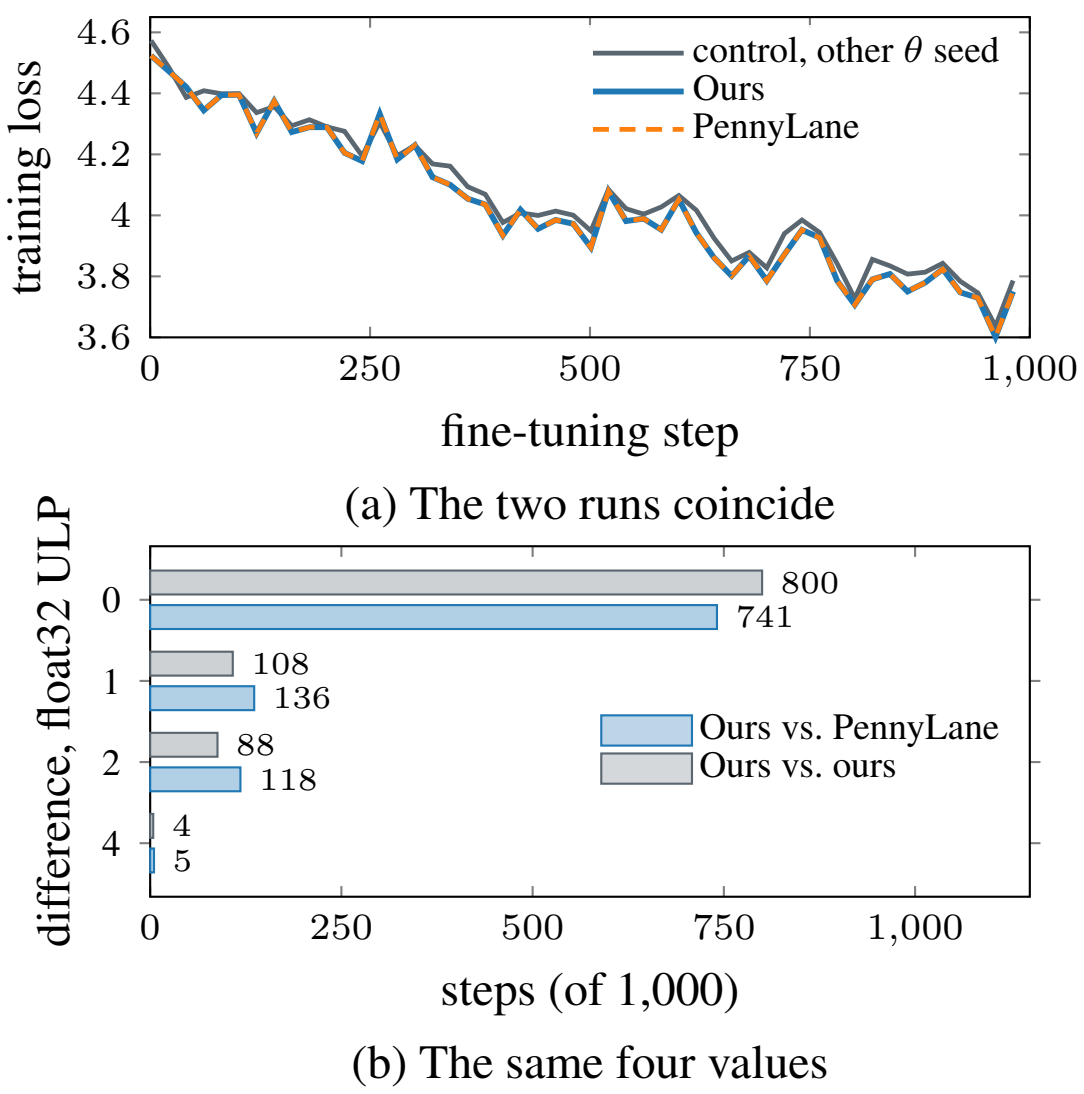
\begin{figure}[t]
\centering
\begin{tikzpicture}[font=\footnotesize]
\begin{axis}[res, name=e2a, height=3.7cm,
  xmin=0, xmax=1000, ymin=3.6, ymax=4.65,
  xtick={0,250,500,750,1000}, ytick={3.6,3.8,4.0,4.2,4.4,4.6},
  xlabel={fine-tuning step}, ylabel={training loss},
  inleg, legend style={at={(0.98,0.98)}, anchor=north east}]
  \addplot[line width=0.9pt, clgray] coordinates {(1,4.57301)(21,4.48602)(41,4.38669)(61,4.40856)(81,4.39878)(101,4.39912)(121,4.33675)(141,4.35666)(161,4.29377)(181,4.31348)(201,4.29000)(221,4.27559)(241,4.19479)(261,4.30528)(281,4.19550)(301,4.22941)(321,4.16859)(341,4.16126)(361,4.09384)(381,4.06891)(401,3.97645)(421,4.00805)(441,3.99963)(461,4.01399)(481,4.00045)(501,3.94928)(521,4.08457)(541,4.02174)(561,4.00403)(581,4.02732)(601,4.06518)(621,4.01653)(641,3.92540)(661,3.85032)(681,3.87865)(701,3.82795)(721,3.94020)(741,3.98474)(761,3.94403)(781,3.84165)(801,3.72749)(821,3.85568)(841,3.83442)(861,3.80731)(881,3.81365)(901,3.84288)(921,3.78380)(941,3.74569)(961,3.63651)(981,3.78621)};
  \addlegendentry{control, other $\theta$ seed}
  \addplot[line width=1.1pt, tabblue] coordinates {(1,4.52355)(21,4.47324)(41,4.42080)(61,4.34429)(81,4.39420)(101,4.39555)(121,4.26946)(141,4.37460)(161,4.27313)(181,4.28898)(201,4.28908)(221,4.20492)(241,4.17799)(261,4.33237)(281,4.18366)(301,4.22976)(321,4.12522)(341,4.10026)(361,4.05449)(381,4.03566)(401,3.93442)(421,4.01835)(441,3.95579)(461,3.98483)(481,3.97235)(501,3.89491)(521,4.07956)(541,3.98126)(561,3.98931)(581,3.95305)(601,4.05239)(621,3.94244)(641,3.86120)(661,3.80152)(681,3.86691)(701,3.78594)(721,3.87170)(741,3.95225)(761,3.92715)(781,3.78556)(801,3.70689)(821,3.79014)(841,3.80772)(861,3.75046)(881,3.77945)(901,3.82392)(921,3.74736)(941,3.72969)(961,3.60152)(981,3.75060)};
  \addlegendentry{\rv{Ours}}
  \addplot[line width=0.9pt, taborange, densely dashed] coordinates {(1,4.52355)(21,4.47324)(41,4.42080)(61,4.34429)(81,4.39420)(101,4.39555)(121,4.26946)(141,4.37460)(161,4.27313)(181,4.28898)(201,4.28908)(221,4.20492)(241,4.17799)(261,4.33237)(281,4.18366)(301,4.22976)(321,4.12522)(341,4.10026)(361,4.05449)(381,4.03566)(401,3.93442)(421,4.01835)(441,3.95579)(461,3.98483)(481,3.97235)(501,3.89491)(521,4.07956)(541,3.98126)(561,3.98931)(581,3.95305)(601,4.05239)(621,3.94244)(641,3.86120)(661,3.80152)(681,3.86691)(701,3.78594)(721,3.87170)(741,3.95225)(761,3.92715)(781,3.78556)(801,3.70689)(821,3.79014)(841,3.80772)(861,3.75046)(881,3.77945)(901,3.82392)(921,3.74736)(941,3.72969)(961,3.60152)(981,3.75060)};
  \addlegendentry{PennyLane}
\end{axis}
\node[font=\footnotesize] at ($(e2a.south)+(0,-1.12)$) {(a) The two runs coincide};

\begin{axis}[res, name=e2b, height=3.9cm, at={(0,-3.7cm)},
  xbar, bar width=4.5pt, enlarge y limits=0.22,
  symbolic y coords={4,2,1,0}, ytick=data,
  xmin=0, xmax=1150, xtick={0,250,500,750,1000},
  nodes near coords, every node near coord/.append style={font=\tiny,
    anchor=west, /pgf/number format/precision=0, /pgf/number format/fixed},
  xlabel={steps (of 1{,}000)}, ylabel={difference, float32 ULP},
  area legend, inleg, legend style={at={(0.98,0.42)}, anchor=east}]
  \addplot[draw=tabblue, fill=tabblue!35, line width=0.4pt] coordinates {(741,0)(136,1)(118,2)(5,4)};
  \addlegendentry{\rv{Ours} vs.\ PennyLane}
  \addplot[draw=clgray,  fill=clgray!30,  line width=0.4pt] coordinates {(800,0)(108,1)(88,2)(4,4)};
  \addlegendentry{\rv{Ours vs.\ ours}}
\end{axis}
\node[font=\footnotesize] at ($(e2b.south)+(0,-1.12)$) {(b) The same four values};
\end{tikzpicture}
\caption{Training over 1{,}000 fine-tuning steps. (a) \rv{Ours} and PennyLane
give one loss curve, with final loss 3.695204 for both, while changing only
the initial $\theta$ gives a different run. (b) Per-step loss differences
between \rv{ours} and PennyLane are 0 to 4 float32 ULP, the same as between two
runs of \rv{ours}.}
\label{fig:e2}
\end{figure}

%% file: figures/fig_width.tex
\begin{figure}[t]
\centering
\begin{tikzpicture}[font=\footnotesize]
\begin{axis}[res,
  ymode=log, xmin=8.7, xmax=12.3, ymin=1.2, ymax=1600, xtick={9,10,11,12},
  xticklabels={9,10,11,12},
  ytick={10,100,1000}, yticklabels={10,100,1000},
  xlabel={qubits $n$ \ ($d = 2^n$)}, ylabel={ms per step, one layer},
  inleg, legend style={at={(0.02,0.98)}, anchor=north west}]
  \addplot[bl]  coordinates {(9,39.6)(10,47.8)(11,82.9)(12,314.4)};
  \addlegendentry{PennyLane}
  \addplot[eqp] coordinates {(9,4.8)(10,5.1)(11,24.7)(12,165.4)};
  \addlegendentry{\rv{Ours}, complex64}
  \addplot[eq]  coordinates {(9,1.9)(10,2.4)(11,10.0)(12,54.1)};
  \addlegendentry{\rv{Ours}}
  \node[font=\scriptsize, fill=white, inner sep=0.5pt, anchor=west]
    at (axis cs:9.07,13.8) {$8.2\times$};
  \node[font=\scriptsize, fill=white, inner sep=0.5pt, anchor=west]
    at (axis cs:9.07,3.0) {$2.5\times$};
  \node[font=\scriptsize, fill=white, inner sep=0.5pt, anchor=east]
    at (axis cs:11.95,228) {$1.9\times$};
  \node[font=\scriptsize, fill=white, inner sep=0.5pt, anchor=east]
    at (axis cs:11.95,94.6) {$3.1\times$};
\end{axis}
\end{tikzpicture}
\caption{Layer width from 9 to 12 qubits at $T=4{,}096$. \rv{Ours} and PennyLane both build $W(\theta)$ once, so this is the engine's edge. It falls from
$21\times$ to $5.8\times$; with \rv{ours} held in \texttt{complex64} like
PennyLane, from $8.2\times$ to $1.9\times$. The build stops being bound by
kernel launches at eleven qubits, after which the real gate set accounts for
most of the gap.}
\label{fig:width}
\end{figure}
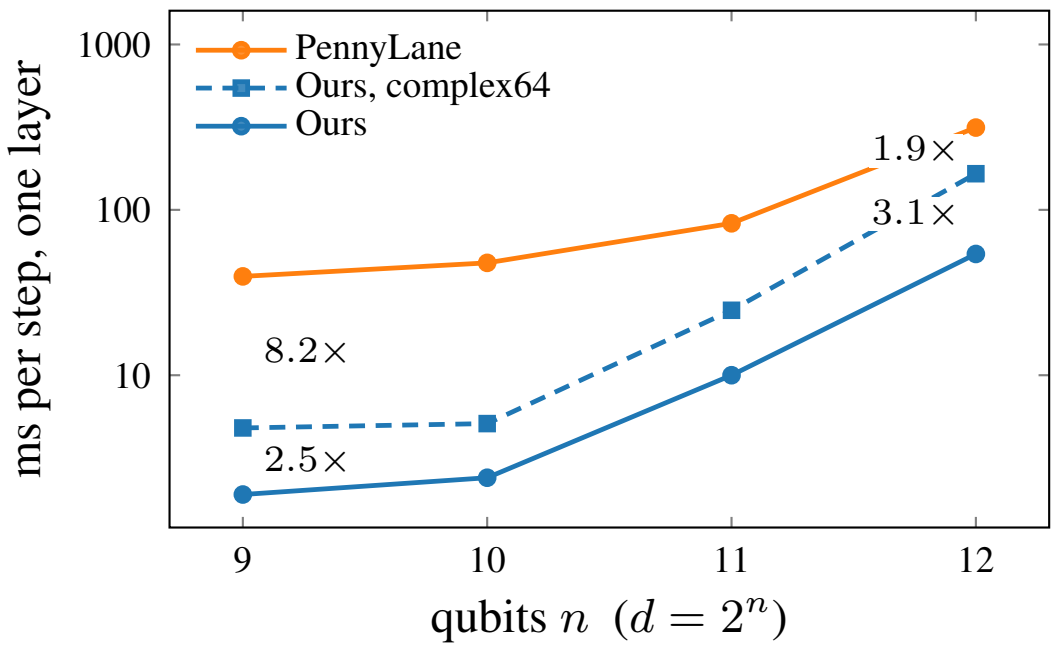

%% file: figures/tab_dtype.tex
\begin{table}[t]
\centering
\caption{Training step of nanoGPT with six quantum layers, fine-tuning, $T = 4{,}096$ tokens, A100-SXM4-80GB, median of three runs. The baselines always hold complex64 and run eagerly. Each row is its own run.}
\label{tab:dtype}
\small
\setlength{\tabcolsep}{3.5pt}
\begin{tabular}{llrrrrr}
\toprule
\multicolumn{2}{l}{\rv{Our state}} & \multicolumn{3}{c}{ms per step} & \multicolumn{2}{c}{\rv{Ours faster}} \\
\cmidrule(lr){3-5}\cmidrule(lr){6-7}
dtype & compile & \rv{Ours} & TQ & PL & vs TQ & vs PL \\
\midrule
real fp32 & yes & 17.7 & 115.0 & 244.0 & 6.5$\times$ & 13.8$\times$ \\
real fp32 & no  & 30.3 & 113.3 & 237.7 & 3.7$\times$ & 7.8$\times$ \\
complex64 & no  & 31.9 & 113.8 & 239.0 & 3.6$\times$ & 7.5$\times$ \\
\bottomrule
\end{tabular}
\end{table}

%% file: figures/tab_buildonce_dtype.tex
\begin{table}[t]
\centering
\caption{Forward pass of one \rv{layer of our method} ($d = 384$, nine qubits), uncompiled, including the product with all tokens: building $W(\theta)$ once against simulating every token. One process, 20 repetitions.}
\label{tab:buildonce_dtype}
\small
\begin{tabular}{lrrr}
\toprule
dtype & Tokens & Build once & Per token \\
      &        & (ms)       & (ms) \\
\midrule
complex64 & 4,096  & 0.86 & 1.43 (1.7$\times$) \\
complex64 & 65,536 & 1.68 & 23.38 (13.9$\times$) \\
\midrule
real fp32 & 4,096  & 0.85 & 0.81 (0.95$\times$) \\
real fp32 & 65,536 & 1.52 & 7.78 (5.1$\times$) \\
\bottomrule
\end{tabular}
\end{table}

%% file: figures/tab_build_dtype.tex
\begin{table}[t]
\centering
\caption{Building $W(\theta)$ and applying it to $4{,}096$ tokens, forward and backward ($d = 2^n$, depth 2, $k = 5$). Speedups over complex64, for real fp32 alone / with compilation; the compiled column is also in ms. One run each.}
\label{tab:build_dtype}
\small
\setlength{\tabcolsep}{3.5pt}
\begin{tabular}{rrrrr}
\toprule
Qubits & complex64 & real fp32 & real fp32  & Speedup \\
       & (ms)      & (ms)      & + compile  & real / + compile \\
\midrule
9  & 7.96  & 5.93  & 2.60  & 1.34 / 3.06 \\
10 & 9.90  & 9.20  & 2.69  & 1.08 / 3.69 \\
11 & 12.15 & 9.72  & 6.84  & 1.25 / 1.78 \\
12 & 30.96 & 22.73 & 21.09 & 1.36 / 1.47 \\
\bottomrule
\end{tabular}
\end{table}

%% file: figures/fig_multigpu.tex
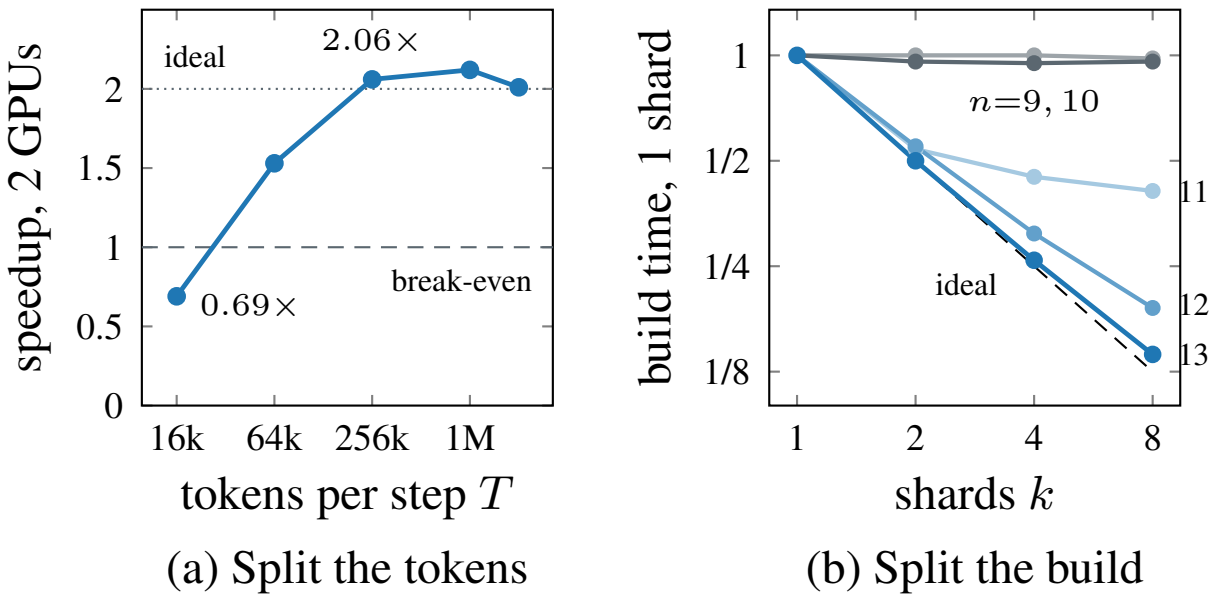
\begin{figure}[t]
\centering
\begin{tikzpicture}[font=\footnotesize]
\begin{axis}[res, name=ga, width=4.3cm, height=4.2cm,
  xmode=log, log basis x=2, xmin=10000, xmax=3400000, ymin=0, ymax=2.5,
  xtick={16384,65536,262144,1048576}, xticklabels={16k,64k,256k,1M},
  ytick={0,0.5,1,1.5,2}, yticklabels={0,0.5,1,1.5,2},
  xlabel={tokens per step $T$}, ylabel={speedup, 2 GPUs}]
  \draw[line width=0.4pt, densely dashed, clgray] (axis cs:10000,1) -- (axis cs:3400000,1);
  \draw[line width=0.4pt, densely dotted, clgray] (axis cs:10000,2) -- (axis cs:3400000,2);
  \addplot[eq] coordinates {(16384,0.69)(65536,1.53)(262144,2.06)(1048576,2.12)(2097152,2.01)};
  \node[font=\tiny, anchor=south west] at (axis cs:10500,2.02) {ideal};
  \node[font=\tiny, anchor=north east] at (axis cs:3300000,0.98) {break-even};
  \node[font=\tiny, anchor=west] at (axis cs:17500,0.62) {$0.69\times$};
  \node[font=\tiny, anchor=south] at (axis cs:262144,2.1) {$2.06\times$};
\end{axis}
\node[font=\footnotesize] at ($(ga.south)+(0,-1.10)$) {(a) Split the tokens};

\begin{axis}[res, name=gb, width=4.3cm, height=4.2cm, at={(4.15cm,0)},
  xmode=log, ymode=log, log basis x=2, log basis y=2,
  xmin=0.85, xmax=9.4, ymin=0.1, ymax=1.35,
  xtick={1,2,4,8}, xticklabels={1,2,4,8},
  ytick={0.125,0.25,0.5,1}, yticklabels={1/8,1/4,1/2,1},
  xlabel={shards $k$}, ylabel={build time, 1 shard}]
  \addplot[line width=0.4pt, black, densely dashed] coordinates {(1,1)(8,0.125)};
  \addplot[line width=0.8pt, clgray!60, mark=*, mark size=1.1pt] coordinates {(1,1)(2,1.00)(4,1.00)(8,0.98)};
  \addplot[line width=0.8pt, clgray, mark=*, mark size=1.1pt] coordinates {(1,1)(2,0.96)(4,0.95)(8,0.96)};
  \addplot[line width=0.8pt, tabblue!40, mark=*, mark size=1.1pt] coordinates {(1,1)(2,0.54)(4,0.45)(8,0.41)};
  \addplot[line width=0.8pt, tabblue!70, mark=*, mark size=1.1pt] coordinates {(1,1)(2,0.55)(4,0.31)(8,0.19)};
  \addplot[line width=0.9pt, tabblue, mark=*, mark size=1.2pt] coordinates {(1,1)(2,0.50)(4,0.26)(8,0.14)};
  \node[font=\tiny, anchor=north] at (axis cs:4,0.9) {$n{=}9,10$};
  \node[font=\tiny, anchor=west] at (axis cs:8.3,0.41) {11};
  \node[font=\tiny, anchor=west] at (axis cs:8.3,0.195) {12};
  \node[font=\tiny, anchor=west] at (axis cs:8.3,0.14) {13};
  \node[font=\tiny, anchor=north east] at (axis cs:3.6,0.27) {ideal};
\end{axis}
\node[font=\footnotesize] at ($(gb.south)+(0,-1.10)$) {(b) Split the build};
\end{tikzpicture}
\caption{A second GPU, \rv{our method} against itself. (a) Token data parallelism,
$d=768$, one layer, forward, backward and optimizer: a loss at $16{,}384$
tokens ($0.69\times$) and 2.0 to $2.1\times$ from $262{,}144$ tokens. (b) Time
to build $1/k$ of the columns of $W(\theta)$, relative to the full build: no
saving up to $n=10$, close to ideal at $n=13$.}
\label{fig:multigpu}
\end{figure}

%% file: figures/fig_memory.tex
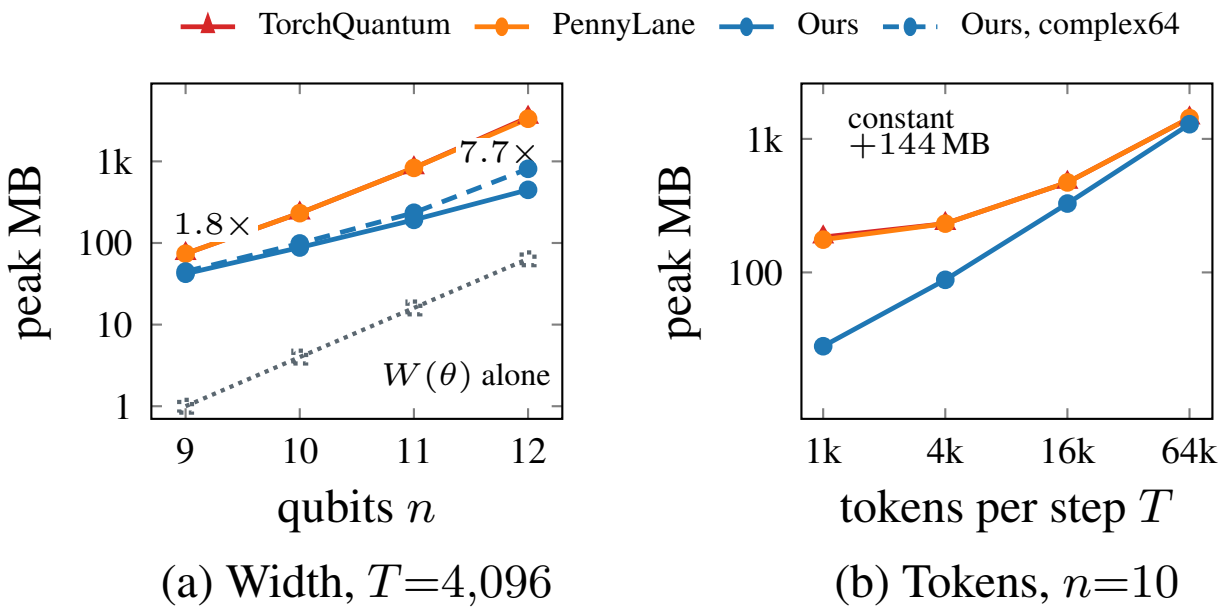
\begin{figure}[t]
\centering
\begin{tikzpicture}[font=\footnotesize]
\begin{axis}[res, name=ma, width=4.3cm, height=3.8cm,
  ymode=log, xmin=8.7, xmax=12.3, ymin=0.7, ymax=9000,
  xtick={9,10,11,12}, xticklabels={9,10,11,12},
  ytick={1,10,100,1000}, yticklabels={1,10,100,1k},
  xlabel={qubits $n$}, ylabel={peak MB},
  legend to name=memleg, legend columns=4,
  legend style={font=\tiny, draw=none, column sep=3pt, nodes={inner sep=1pt}},
  legend image post style={xscale=0.6},
]
  \addplot[tq] coordinates {(9,74.0)(10,232.0)(11,832.0)(12,3456.1)};
  \addlegendentry{TorchQuantum}
  \addplot[bl] coordinates {(9,74.0)(10,232.0)(11,832.1)(12,3328.1)};
  \addlegendentry{PennyLane}
  \addplot[eq] coordinates {(9,42.0)(10,88.0)(11,192.0)(12,448.0)};
  \addlegendentry{\rv{Ours}}
  \addplot[eq, densely dashed, mark options={solid}]
    coordinates {(9,44.7)(10,98.7)(11,234.7)(12,810.7)};
  \addlegendentry{\rv{Ours}, complex64}
  \addplot[forget plot, line width=0.8pt, clgray, densely dotted, mark=square, mark size=1.2pt]
    coordinates {(9,1.0)(10,4.0)(11,16.0)(12,64.0)};
  \node[font=\tiny, anchor=north west] at (axis cs:10.55,6) {$W(\theta)$ alone};
  \node[font=\tiny, fill=white, inner sep=0.5pt] at (axis cs:9.25,160) {$1.8\times$};
  \node[font=\tiny, fill=white, inner sep=0.5pt] at (axis cs:11.75,1250) {$7.7\times$};
\end{axis}
\node[font=\footnotesize] at ($(ma.south)+(0,-1.10)$) {(a) Width, $T{=}4{,}096$};

\begin{axis}[res, name=mb, width=4.3cm, height=3.8cm, at={(4.3cm,0)},
  xmode=log, ymode=log, log basis x=2, xmin=800, xmax=85000, ymin=8, ymax=2600,
  xtick={1024,4096,16384,65536}, xticklabels={1k,4k,16k,64k},
  ytick={100,1000}, yticklabels={100,1k},
  xlabel={tokens per step $T$}, ylabel={peak MB}]
  \addplot[tq] coordinates {(1024,184.0)(4096,232.0)(16384,472.0)(65536,1432.0)};
  \addplot[bl] coordinates {(1024,176.0)(4096,232.0)(16384,472.0)(65536,1432.0)};
  \addplot[eq] coordinates {(1024,28.0)(4096,88.0)(16384,328.0)(65536,1288.0)};
  \node[font=\tiny, anchor=north west, align=left] at (axis cs:1100,2300)
    {constant\\[-2pt]$+144$\,MB};
\end{axis}
\node[font=\footnotesize] at ($(mb.south)+(0,-1.10)$) {(b) Tokens, $n{=}10$};
\node[anchor=south] at ($(ma.north)!0.5!(mb.north)+(0,0.05)$) {\pgfplotslegendfromname{memleg}};
\end{tikzpicture}
\caption{Peak memory of one training step. (a) Across layer widths, the
matrix \rv{our method} builds is 64\,MB of its 448\,MB peak at $n{=}12$, while the
baselines hold 3.3 to 3.5\,GB. Held in \texttt{complex64}, the baselines'
dtype, \rv{ours} still peaks $4.3\times$ below TorchQuantum at $n{=}12$. (b) Across tokens per step, all simulators
grow at the same rate, and the baselines carry a fixed 144\,MB more
from 4{,}096 tokens.}
\label{fig:memory}
\end{figure}